\documentclass[11pt]{article}

\usepackage[margin=1in]{geometry}
\usepackage{amsmath,amssymb,amsthm,mathtools}
\usepackage[T1]{fontenc}
\usepackage{lmodern}
\usepackage{microtype}
\usepackage{booktabs}
\usepackage{tabularx}
\usepackage{array}
\usepackage{xcolor}
\usepackage{tikz}
\usetikzlibrary{arrows.meta,positioning,shapes.geometric,fit,calc}
\usepackage[colorlinks=true,linkcolor=blue!60!black,citecolor=blue!60!black,urlcolor=blue!60!black]{hyperref}

\usepackage[ruled,vlined,linesnumbered]{algorithm2e}
\DontPrintSemicolon
\SetKwProg{Fn}{function}{:}{}
\SetKwFor{ForEach}{foreach}{do}{}
\SetKwComment{tcp}{// }{}
\SetCommentSty{textit}

\makeatletter
\def\@listI{\leftmargin\leftmargini \parsep 0pt \topsep 3.5pt plus 1pt minus 1pt \itemsep 1.5pt plus 0.5pt minus 0.5pt}
\let\@listi\@listI
\makeatother
\theoremstyle{plain}
\newtheorem{theorem}{Theorem}[section]
\newtheorem{lemma}[theorem]{Lemma}
\newtheorem{proposition}[theorem]{Proposition}

\theoremstyle{definition}
\newtheorem{definition}[theorem]{Definition}

\newcommand{\F}{\mathbb{F}}
\newcommand{\N}{\mathbb{N}}
\newcommand{\E}{\mathbb{E}}
\newcommand{\Prb}{\Pr}
\newcommand{\rank}{\operatorname{rank}}
\newcommand{\mat}[1]{\mathbf{#1}}
\newcommand{\vecb}[1]{\mathbf{#1}}
\newcommand{\ip}[2]{\langle #1, #2 \rangle}
\newcommand{\Ssafe}{\mathcal{S}_{\mathrm{safe}}}
\newcommand{\Prk}{\mathcal{P}_{\mathrm{RK}}}
\newcommand{\var}[1]{\textnormal{\texttt{#1}}}
\newcommand{\role}[1]{\textnormal{\texttt{#1}}}
\newcommand{\proc}[1]{\textnormal{\textsc{#1}}}

\title{Matrix-based information spreading over the binary field: Applications to self-stabilizing ranking and leader election}
\author{Haruki Kanaya\thanks{Corresponding author: \texttt{kanaya.haruki.kk3@naist.ac.jp}}$^{\;1}$,
Taisho Sasada$^{1}$, Fukuhito Ooshita$^{2}$, and Michiko Inoue$^{1}$\\[4pt]
$^{1}$Nara Institute of Science and Technology, Japan\\[2pt]
$^{2}$University of Hyogo, Japan}
\date{}

\begin{document}
\maketitle

\begin{abstract}
We study self-stabilizing leader election in the population protocol model, assuming exact knowledge of the population size $n$. We focus on non-silent protocols. Burman, Chen, Chen, Doty, Nowak, Severson, and Xu (PODC 2021) first proposed a protocol with $2^{O(n^\rho \log n)}$ states, parameterized by $\rho\in \Theta(1) \cup \Theta(\log n)$: when $\rho = \Theta(1)$, it stabilizes within $O(\rho n^{1/(\rho+1)})$ parallel time in expectation and $O(\rho n^{1/(\rho+1)} \log n)$ parallel time with high probability, whereas when $\rho = \Theta(\log n)$, it stabilizes within the optimal $O(\log n)$ parallel time both in expectation and with high probability. Recently, Austin, Berenbrink, Friedetzky, G\"otte, and Hintze (PODC 2025) proposed a protocol that, for an integer parameter satisfying $1 \le \rho < n/2$, uses $2^{O(\rho^2 \log n)}$ states and stabilizes within $O(n/\rho \cdot \log n)$ parallel time both in expectation and with high probability. Subsequently, Sudo (PODC 2026) proposed a protocol that, for an integer parameter satisfying $2 \le \rho \le \sqrt{n}$, uses $2^{2\rho \log_2^2 \rho + O(\log n)}$ states and stabilizes within $O(n/\rho \cdot \log \rho)$ parallel time in expectation and $O(n/\rho \cdot \log \rho \log n)$ parallel time with high probability. We propose a protocol that, for an integer parameter satisfying $2 \le \rho \le n$, uses $2^{\rho + O(\log n)}$ states and stabilizes within $O(n/\rho \cdot \log \rho)$ parallel time in expectation and $O(n/\rho \cdot \log n)$ parallel time with high probability. To achieve this speedup with small state space, we introduce a matrix-based information-spreading technique over the binary field $\F_2$: by representing agent states as rows of binary matrices and applying locally invertible row operations upon pairwise interactions, any rank collision or state inconsistency spreads epidemically in logarithmic local time while keeping valid configurations closed, using only $\rho + O(1)$ auxiliary bits per agent. Our protocol improves the dependence of the state-complexity bound on $\rho$ compared with that of Austin et al., while preserving the same stabilization-time guarantee. Compared with Sudo's protocol, our protocol matches its expected stabilization-time bound and improves its high-probability stabilization-time bound by a factor of $\log \rho$ for $2 \le \rho \le \sqrt{n}$. Furthermore, when $\rho = \Omega(\log n)$ and $\rho \le \sqrt{n}$, it achieves a smaller asymptotic state-complexity bound. It achieves the optimal stabilization time when $\rho = \Theta(n)$.
\end{abstract}


\section{Introduction}\label{sec:intro}

We study \emph{self-stabilizing leader election} in the \emph{population protocol model}~\cite{AAD+06}. A \emph{population} consists of $n \ge 2$ anonymous finite-state machines called \emph{agents}. At each discrete step, a \emph{uniform random scheduler} picks an ordered pair of distinct agents---an \emph{initiator} and a \emph{responder}---uniformly at random for a \emph{pairwise interaction}, updating both states via a deterministic transition function. Each agent maps its state to an output symbol. The global assignment of states is a \emph{configuration}, which is \emph{safe} if no agent ever changes its output in any subsequent execution. We measure \emph{space complexity} (states per agent) and \emph{stabilization time} in \emph{parallel time} (interactions divided by $n$) until reaching a safe configuration. Throughout, \emph{with high probability (w.h.p.)} means probability $1 - O(1/n)$.

In \emph{self-stabilizing leader election}, starting from \emph{any} arbitrary initial configuration (modeling arbitrary transient faults), the population must reach with probability $1$ a safe configuration where one agent outputs $\texttt{L}$ (leader) and all others output $\texttt{F}$ (follower). Cai, Izumi, and Wada~\cite{CIW12} showed that this requires exact knowledge of $n$ and at least $n$ states per agent. In \emph{self-stabilizing ranking}, the population must reach a safe configuration where the $n$ agents output the distinct ranks $1, \dots, n$; any ranking protocol immediately solves leader election (designating rank~$1$ as leader).

A protocol is \emph{silent} if, starting from every initial configuration, it reaches with probability $1$ a configuration where agent states never change again, and \emph{non-silent} otherwise. Burman, Chen, Chen, Doty, Nowak, Severson, and Xu~\cite{BCC+21} proved that any silent self-stabilizing leader election protocol requires $\Omega(n)$ expected parallel time and $\Omega(n \log n)$ parallel time to succeed w.h.p.\ (i.e., with failure probability $O(1/n)$). Achieving \emph{sublinear} ($o(n)$) stabilization time therefore requires non-silent protocols, where a rich time--space trade-off arises.

\subsection{Our Contribution and Significance}

We introduce a \emph{matrix-based information-spreading} technique over the binary field $\F_2$ that accelerates verification via locally invertible matrix operations, and apply it to solve self-stabilizing ranking---and hence leader election---with an improved time--space trade-off across the full range $2 \le \rho \le n$.

\begin{theorem}[Main Theorem]\label{thm:main}
For every integer $2 \le \rho \le n$, there exists a self-stabilizing ranking protocol using $2^{\rho + O(\log n)}$ states and stabilizing from every initial configuration in $O(n/\rho \cdot \log \rho)$ expected parallel time and $O(n/\rho \cdot \log n)$ parallel time w.h.p.
\end{theorem}

\begin{table}[!htbp]
\centering
\caption{Comparison of non-silent self-stabilizing leader election protocols (integer parameters). Note that for $2 \le \rho \le 8$, our protocol is silent.}
\label{tab:comparison}
\resizebox{\linewidth}{!}{%
\begin{tabular}{@{}ccccc@{}}
\toprule
Protocol & Expected time & w.h.p.\ time & \#states & Parameter \\
\midrule
\cite{BCC+21} & $O(\log n)$ & $O(\log n)$ & $2^{n^{O(\log n)}}$ & -- \\
\cite{BCC+21} & $O(\rho n^{1/(\rho+1)})$ & $O(\rho n^{1/(\rho+1)} \log n)$ & $2^{O(n^\rho \log n)}$ & $\rho = \Theta(1)$ \\
\cite{ABF+25} & $O(n/\rho \cdot \log n)$ & $O(n/\rho \cdot \log n)$ & $2^{O(\rho^2 \log n)}$ & $1 \le \rho < n/2$ \\
\cite{Sud26} & $O(n/\rho \cdot \log \rho)$ & $O(n/\rho \cdot \log \rho \log n)$ & $2^{2\rho \log_2^2 \rho + O(\log n)}$ & $2 \le \rho \le \sqrt{n}$ \\
\textbf{Theorem~\ref{thm:main}} & $O(n/\rho \cdot \log \rho)$ & $O(n/\rho \cdot \log n)$ & $2^{\rho + O(\log n)}$ & $2 \le \rho \le n$ \\
($\rho = \Theta(\log n)$) & $O(n \log\log n / \log n)$ & $O(n)$ & $n^{O(1)}$ & -- \\
($\rho = n$) & $O(\log n)$ & $O(\log n)$ & $2^{n + O(\log n)}$ & -- \\
\midrule
Lower Bounds~\cite{CIW12} & -- & -- & $n$ & -- \\
Lower Bounds (trivial) & $\Omega(\log n)$ & $\Omega(\log n)$ & -- & --\\
\bottomrule
\end{tabular}}
\end{table}

\paragraph{Contribution of this work.}
Table~\ref{tab:comparison} compares Theorem~\ref{thm:main} with all prior non-silent self-stabilizing leader election protocols~\cite{BCC+21,ABF+25,Sud26}. Our protocol delivers three advances:
\begin{enumerate}
  \item \emph{Exponential space reduction over~\cite{ABF+25} and optimal time with $2^{n+O(\log n)}$ states.} Austin, Berenbrink, Friedetzky, Götte, and Hintze~\cite{ABF+25} achieved $O(n/\rho \cdot \log n)$ time (in expectation and w.h.p.) using $2^{O(\rho^2 \log n)}$ states ($1 \le \rho < n/2$). Theorem~\ref{thm:main} reduces states to $2^{\rho + O(\log n)}$ while preserving $O(n/\rho \cdot \log n)$ w.h.p.\ time and improving expected time to $O(n/\rho \cdot \log \rho)$. At $\rho = \Theta(n)$, we obtain optimal $\Theta(\log n)$ stabilization time\footnote{From an all-leader configuration, at least $n-1$ agents must interact before one leader remains, taking $\Omega(\log n)$ parallel time.} with $2^{n+O(\log n)}$ states, improving upon $2^{O(n^2 \log n)}$~\cite{ABF+25} and $2^{n^{O(\log n)}}$~\cite{BCC+21}.
  \item \emph{Simultaneous improvements over~\cite{Sud26} and removal of the $\rho \le \sqrt{n}$ barrier.} Sudo~\cite{Sud26} achieved $O(n/\rho \cdot \log \rho)$ expected and $O(n/\rho \cdot \log \rho \log n)$ w.h.p.\ time with $2^{2\rho \log_2^2 \rho + O(\log n)}$ states,\footnote{Constant factors in the exponent can be absorbed by rescaling $\rho$ without changing asymptotic time.} restricted to $2 \le \rho \le \sqrt{n}$. We lift $\rho \le \sqrt{n}$ to $2 \le \rho \le n$, shave a $\log \rho$ factor off w.h.p.\ time, and strictly reduce states whenever $\Omega(\log n) = \rho \le \sqrt{n}$ (for $\rho = \Theta(\log n)$, yielding $n^{O(1)}$ states, $O(n\log\log n / \log n)$ expected time, and $O(n)$ w.h.p.\ time).
  \item \emph{Fast collision detection via matrix-based information spreading over $\F_2$.} When a protocol assigns ranks in $\{1, \dots, n\}$ and designates rank~$1$ as the leader, a missing leader implies---by the pigeonhole principle---that at least two agents share the same rank; conversely, pairwise distinct ranks guarantee a unique leader. Detecting a missing leader thus reduces to \emph{rank collision detection}. Under a uniform random scheduler, however, two colliding agents meet directly only in $\Theta(n)$ parallel time, so naive pairwise comparison requires $\Omega(n)$ time, whereas prior fast detectors~\cite{BCC+21,ABF+25,Sud26} accelerate detection by propagating and storing large lists of observed ranks or interaction histories. Instead, our matrix-based information-spreading mechanism over $\F_2$ encodes global rank uniqueness and state consistency in two binary error matrices updated via locally invertible row operations on each interaction, spreading any rank collision or state inconsistency epidemically in logarithmic local time using only $\rho + O(1)$ auxiliary bits per agent while keeping valid configurations closed.
\end{enumerate}

\paragraph{Related work.}
For \emph{silent} self-stabilizing leader election, \cite{CIW12} gave an $n$-state protocol ($O(n^2)$ time~\cite{BCC+21}), \cite{BCC+21} matched the $\Omega(n)$ expected / $\Omega(n\log n)$ w.h.p.\ lower bounds with $O(n)$ states, and recent works achieved $O(n\log n)$ time with $n + O(\log^2 n)$~\cite{BEG+25} and $n + O(\log n)$ states~\cite{GGS25} (as well as $n+1$ states in $O(n^{7/4}\log^2 n)$ time~\cite{GGS25}). For standalone (non-self-stabilizing) collision detection, \cite{AS26} achieved $O(\sqrt{n\log n})$ expected and $O(\sqrt{n}\log^{3/2} n)$ w.h.p.\ time using $\tilde{O}(n)$ additional states w.h.p.\ (excluding the input rank). Non-self-stabilizing leader election~\cite{AAD+06,AG15,AAE+17,BCE+17,BKK+18,DS18,GSU19,SM20,BGK20,SOI+20,GS21,MST22} reaches optimal $O(\log n)$ expected time and $O(\log\log n)$ states~\cite{BGK20}; non-self-stabilizing ranking appears in~\cite{BBS19,GJL+25}. Related settings include restricted graphs~\cite{AAF+08,CC19,CC20,CP07,SSN+21,YSM21,YSO+23,AGR22,ARV25}, failure-detector oracles~\cite{FJ06,BBB13,BBBD16,CP07}, and loose stabilization~\cite{SNY+12,Izu15,SOK+19a,SOK+19b,SOK+20a,SOK+20b,SEI+21,KES+25}.

\section{Preliminaries}\label{sec:prelim}

A population of $n \geq 2$ agents is modeled as a complete directed graph $G=(V,E)$, where $V$ is the set of $n$ agents and $E=\{(u,v)\in V\times V\mid u\neq v\}$ is the set of ordered pairs of agents that can interact. A \emph{protocol} is a 4-tuple $\mathcal{P} = (Q, Y, \delta_{\mathrm{tr}}, \pi_{\mathrm{out}})$, where $Q$ is a finite set of agent states, $Y$ is a set of outputs, $\delta_{\mathrm{tr}} \colon Q^2 \to Q^2$ is a transition function, and $\pi_{\mathrm{out}} \colon Q \to Y$ is an output function. We denote the value of variable $\var{var}$ of agent $v$ by $v.\var{var}$. A \emph{configuration} $C : V \to Q$ assigns states to all agents ($\mathcal{C}_{\mathrm{all}}(\mathcal{P})$ is the set of all configurations). An interaction $(u,v) \in E$ transitions $C$ to $C'$ (written $C \xrightarrow{(u,v)} C'$) if $(C'(u), C'(v)) = \delta_{\mathrm{tr}}(C(u), C(v))$ and $C'(w) = C(w)$ for all $w \in V \setminus \{u,v\}$.

A \emph{uniform random scheduler} $\Gamma = \Gamma_0, \Gamma_1, \dots$ selects $\Gamma_t \in E$ independently and uniformly ($\Prb(\Gamma_t = (u,v)) = \frac{1}{n(n-1)}$). The \emph{execution} $\Xi_{\mathcal{P}}(C_0, \Gamma) = C_0, C_1, \dots$ satisfies $C_{i-1} \xrightarrow{\Gamma_{i-1}} C_i$. A configuration $C$ is \emph{safe} (resp.\ \emph{silent}) if, in every execution from $C$, all agent outputs (resp.\ states) never change; $\mathcal{P}$ is \emph{silent} if it reaches a silent configuration with probability $1$ from every $C_0$. The \emph{parallel time} is the number of interactions divided by $n$, the \emph{stabilization time} is the parallel time to reach a safe configuration, and the \emph{space complexity} is $|Q|$.

\begin{definition}[Self-stabilizing leader election and ranking]\label{def:problems}
A protocol solves \emph{self-stabilizing leader election} (resp.\ \emph{ranking}) if, from every $C_0 \in \mathcal{C}_{\mathrm{all}}(\mathcal{P})$, $\Xi_{\mathcal{P}}(C_0, \Gamma)$ reaches with probability $1$ a safe configuration where one agent outputs $\texttt{L}$ and all others output $\texttt{F}$ (resp.\ for each $i \in \{1, \dots, n\}$, some agent outputs $i$).
\end{definition}

\section{Technical Overview}\label{sec:outline}

We outline $\Prk$: Section~\ref{sec:verification} proves our verification phase; Sections~\ref{sec:ranking}--\ref{sec:mainproof} cover ranking, resetting, and Theorem~\ref{thm:main} (full ranking pseudocode, and omitted proofs in Appendices~\ref{app:ranking}--\ref{app:params}).

\subsection{Architecture and Phase Structure}

Each agent $a$ maintains $a.\var{role} \in \{\role{Resetting}, \role{Ranking}, \role{Verification}\}$ and $a.\var{rank} \in \{1, \dots, n\} \cup \{\bot\}$; we call $a.\var{rank}$ \emph{valid} if $a.\var{rank} \neq \bot$ (and \emph{invalid} otherwise). Agent $a$ outputs $a.\var{rank}$ if it is valid and $1$ otherwise (and $\texttt{L}$ iff its output is $1$ for leader election).
We refer to all state variables other than $\var{rank}$ and $\var{role}$ as \emph{auxiliary variables}. The protocol consists of three phases whose auxiliary state spaces are pairwise disjoint:
\begin{enumerate}
  \item \emph{Verification} ($2^{\rho+O(1)}$ auxiliary states, Section~\ref{sec:verification}): detects duplicate ranks or inconsistent auxiliary states and triggers a reset, transitioning into the resetting phase.
  \item \emph{Resetting} ($O(\log^2 n)$ states, Section~\ref{sec:resetting}): propagates resets epidemically to bring all agents into a properly initialized configuration and restart the ranking phase.
  \item \emph{Ranking} ($n^{O(1)}$ states for $\rho^2 \le n$, $2^{\rho+O(\log n)}$ states for $\rho^2 > n$, Section~\ref{sec:ranking}): assigns distinct ranks in $\{1, \dots, n\}$ w.h.p.\ and transitions into the verification phase with initialized auxiliary states.
\end{enumerate}
Once the population stabilizes in a safe configuration with pairwise distinct ranks and consistent auxiliary states, all agents remain permanently in $\role{Verification}$ without ever triggering a reset or changing their ranks (and hence their outputs); for $\rho > 8$ they continuously update their verification vectors, whereas for $2 \le \rho \le 8$ their states remain fixed once stabilized (Section~\ref{sec:outline-verif}).

\subsection{Verification (Collision Detection)}\label{sec:outline-verif}

We build a two-layer $\F_2$-matrix mechanism detecting any duplicate rank or inconsistent state in $O(n/\rho \cdot \log \rho)$ expected ($O(n/\rho \cdot \log n)$ w.h.p.) time with $2^{\rho+O(1)}$ auxiliary states while keeping valid configurations closed; we first explain the unpartitioned scheme ($\Theta(n)$ auxiliary bits per agent), then partition ranks into $\Theta(\rho)$-sized groups.

\paragraph{Spreading inconsistency via rank-parity vectors.}
First consider an initialized configuration in which every agent $u$ holds a rank $p_u \in \{1, \dots, n\}$. Each agent $u$ maintains two binary rank-parity vectors $\vecb{x}_u, \vecb{w}_u \in \F_2^n$, both initialized to the $p_u$-th standard basis vector $\vecb{e}_{p_u}$: the $j$-th entry of each vector tracks the parity of how many times rank $j$ has been accumulated into that vector (initially $1$ if $p_u = j$, and $0$ otherwise), where $\vecb{x}_u$ accumulates $\F_2$-linear combinations of ranks when $u$ acts as an initiator and $\vecb{w}_u$ does so when $u$ acts as a responder. Letting $\ip{\cdot}{\cdot}$ denote the inner product over $\F_2$, to detect rank collisions or inconsistent (e.g., corrupted initial) states, on an interaction $(u, v)$ (initiator $u$, responder $v$) the agents first verify $\ip{\vecb{x}_u}{\vecb{w}_u} = \ip{\vecb{x}_v}{\vecb{w}_v} = 1$ (local checks) and $p_u \neq p_v$, $\ip{\vecb{x}_u}{\vecb{w}_v} = \ip{\vecb{x}_v}{\vecb{w}_u} = 0$ (pairwise checks), triggering a reset if any check fails; otherwise, they update $\vecb{x}_u \leftarrow \vecb{x}_u + \vecb{x}_v$ and $\vecb{w}_v \leftarrow \vecb{w}_v + \vecb{w}_u$ over $\F_2$. To express this globally, index agents by $1, \dots, n$ (for analysis), let $\mat{I}$ and $\mat{0}$ denote the $n \times n$ identity and all-zero matrices over $\F_2$, and let $\mat{P} \in \F_2^{n \times n}$ have row $i$ equal to $\vecb{e}_{p_i}$. Over $\F_2$, $(\mat{P}\mat{P}^\top)_{i,j} = 1 \iff p_i = p_j$, so $\mat{P}\mat{P}^\top = \mat{I}$ iff all ranks are distinct. Stacking $\vecb{x}_i, \vecb{w}_i$ as rows of matrices $\mat{X}, \mat{W} \in \F_2^{n \times n}$ (initialized to $\mat{P}$), we define the first error matrix $\mat{H} := \mat{X}\mat{W}^\top + \mat{I}$; the above checks pass if and only if $p_u \neq p_v$ and the $2 \times 2$ principal submatrix of $\mat{H}$ indexed by $\{u,v\}$ is zero. Letting $\mat{E}_{u,v} \in \F_2^{n \times n}$ have a single $1$ at $(u, v)$ and $0$s elsewhere, and setting $\mat{A} = \mat{I} + \mat{E}_{u,v}$ ($\mat{A}^2 = \mat{I}$ over $\F_2$), the updated matrices satisfy $\mat{X}' \gets \mat{A}\mat{X}$ and $\mat{W}' \gets \mat{A}^\top \mat{W}$. Then $\mat{H}' = \mat{A}\mat{H}\mat{A}$, giving: (i)~\emph{local checkability} of the $2 \times 2$ submatrix of $\mat{H}$ on $\{u,v\}$; (ii)~\emph{closure of zero and non-zero properties}, as $\mat{A}$ is invertible; hence, when $\mat{X}, \mat{W}$ start at $\mat{P}$, distinct ranks keep $\mat{H} = \mat{0}$ forever so every check passes and no reset is ever triggered, whereas any rank collision (or corrupted state with $\mat{H} \neq \mat{0}$) keeps $\mat{H}$ nonzero forever; and (iii)~\emph{epidemic spreading}: right multiplication by $\mat{A}$ preserves whether each row is zero, while left multiplication by $\mat{A}$ adds row $v$ to row $u$, intuitively spreading nonzero rows until an interacting pair encounters a nonzero entry in its $2 \times 2$ submatrix and detects the inconsistency---triggering a reset---in $O(\log n)$ parallel time (proved in Section~\ref{sec:verification}).

\paragraph{Detecting inconsistent states.}
In an arbitrary initial configuration (where $\mat{X}, \mat{W}$ need not start at $\mat{P}$), an adversary can set $\mat{H} = \mat{0}$ even when $\mat{P}\mat{P}^\top \neq \mat{I}$, and $(\mat{X}, \mat{W})$ never inspects $\mat{P}$ again. So we introduce another error matrix that inevitably inspects $\mat{P}$. Specifically, each agent $i$ additionally stores $\vecb{y}_i, \vecb{z}_i \in \F_2^n$, stacked as rows of $\mat{Y}, \mat{Z} \in \F_2^{n \times n}$ (initialized to $\vecb{0}$ upon entering Verification). We define the second error matrix $\mat{D} := \mat{Y}\mat{P}^\top + \mat{X}\mat{Z}^\top$, whose $(u,v)$-entry $\vecb{y}_u[p_v] + \ip{\vecb{x}_u}{\vecb{z}_v}$ is locally checkable. Alongside the checks on $\mat{H}$, interacting agents verify that the $2 \times 2$ submatrix of $\mat{D}$ on $\{u,v\}$ is zero, triggering a reset otherwise. With $\mat{B} = \mat{E}_{u,u} + \mat{E}_{v,v}$, updating $\mat{Y}' \gets \mat{A}\mat{Y} + \mat{B}\mat{P}$ and $\mat{Z}' \gets \mat{Z} + \mat{B}\mat{W}'$ yields $\mat{D}' = \mat{A}\mat{D} + \mat{B}(\mat{P}\mat{P}^\top + \mat{I})$ whenever $\mat{H} = \mat{0}$. Thus distinct ranks preserve $\mat{H} = \mat{D} = \mat{0}$ forever, whereas detection via $\mat{D}$ occurs either when $\mat{D}$ is initially nonzero due to an inconsistent state or when a duplicate rank injects nonzero entries into $\mat{D}$ on its first interaction (or collides directly). Unlike $\mat{H}$, cancellations from the additive term $\mat{B}(\mat{P}\mat{P}^\top + \mat{I})$ can temporarily turn $\mat{D}$ back to zero when duplicate ranks exist; nevertheless, because the underlying rank collision persists, subsequent interactions regenerate nonzero entries in $\mat{D}$, and detection still completes in $O(\log n)$ parallel time (proved in Section~\ref{sec:verification}). Once a global reset completes, the ranking phase reinitializes all agents cleanly with distinct ranks w.h.p., and each agent initializes its own verification vectors to $\vecb{x}_u = \vecb{w}_u = \vecb{e}_{p_u}$ and $\vecb{y}_u = \vecb{z}_u = \vecb{0}$ upon entering $\role{Verification}$. Because agents enter $\role{Verification}$ asynchronously and early entrants may already update their vectors before later entrants arrive, the global configuration when all agents are in $\role{Verification}$ need not satisfy $\mat{X} = \mat{W} = \mat{P}$ and $\mat{Y} = \mat{Z} = \mat{0}$; rather, the invariant $\mat{H} = \mat{D} = \mat{0}$ is preserved throughout, after which no further reset from state inconsistency occurs.

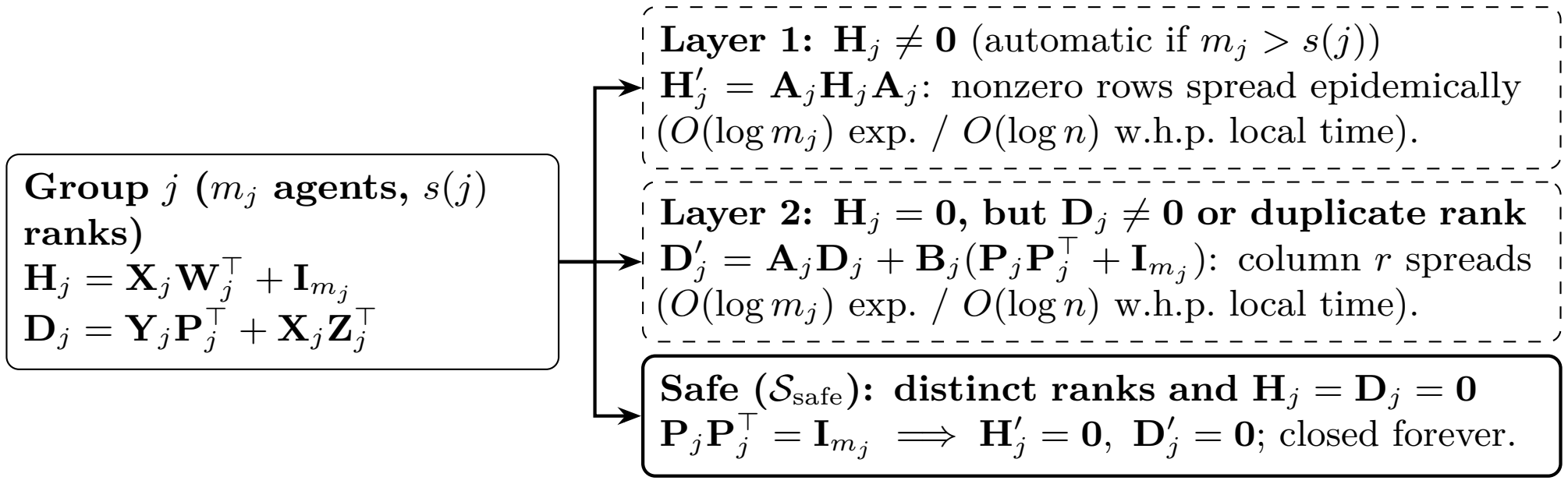
\begin{figure}[!htbp]
\centering
\begin{tikzpicture}[
  box/.style={draw=black, rounded corners=3pt, fill=white, inner sep=4pt, align=left, font=\footnotesize},
  warnbox/.style={draw=black, dashed, rounded corners=3pt, fill=white, inner sep=4pt, align=left, font=\footnotesize},
  okbox/.style={draw=black, thick, rounded corners=3pt, fill=white, inner sep=4pt, align=left, font=\footnotesize},
  arr/.style={-{Stealth[length=2mm]}, thick, black}
]
\node[box, text width=4.4cm] (check) {
  \textbf{Group $j$ ($m_j$ agents, $s(j)$ ranks)}\\
  $\mat{H}_j = \mat{X}_j\mat{W}_j^\top + \mat{I}_{m_j}$\\
  $\mat{D}_j = \mat{Y}_j\mat{P}_j^\top + \mat{X}_j\mat{Z}_j^\top$
};

\node[warnbox, right=0.7cm of check, text width=7.5cm] (caseD) {
  \textbf{Layer 2: $\mat{H}_j = \mat{0}$, but $\mat{D}_j \neq \mat{0}$ or duplicate rank}\\
  $\mat{D}'_j = \mat{A}_j \mat{D}_j + \mat{B}_j(\mat{P}_j\mat{P}_j^\top + \mat{I}_{m_j})$: column $r$ spreads ($O(\log m_j)$ exp.\ / $O(\log n)$ w.h.p.\ local time).
};

\node[warnbox, above=0.10cm of caseD, text width=7.5cm] (caseH) {
  \textbf{Layer 1: $\mat{H}_j \neq \mat{0}$} (automatic if $m_j > s(j)$)\\
  $\mat{H}'_j = \mat{A}_j \mat{H}_j \mat{A}_j$: nonzero rows spread epidemically ($O(\log m_j)$ exp.\ / $O(\log n)$ w.h.p.\ local time).
};

\node[okbox, below=0.10cm of caseD, text width=7.5cm] (safe) {
  \textbf{Safe ($\Ssafe$): distinct ranks and $\mat{H}_j = \mat{D}_j = \mat{0}$}\\
  $\mat{P}_j\mat{P}_j^\top = \mat{I}_{m_j} \implies \mat{H}'_j = \mat{0},\ \mat{D}'_j = \mat{0}$; closed forever.
};

\draw[arr] (check.east) -- ++(0.30,0) |- (caseH.west);
\draw[arr] (check.east) -- ++(0.30,0) |- (caseD.west);
\draw[arr] (check.east) -- ++(0.30,0) |- (safe.west);
\end{tikzpicture}
\caption{Two-layer matrix verification within rank group $j$.}
\label{fig:verif-arch}
\end{figure}

\paragraph{Rank partitioning.}
To reduce the auxiliary space from $4n$ to $\rho + O(1)$ bits per agent, set $\mu = \lceil \rho/8 \rceil$ and partition $\{1, \dots, n\}$ into $\lfloor n/\mu \rfloor$ consecutive groups, where group $j \in \{1, \dots, \lfloor n/\mu \rfloor\}$ has size $s(j) \in [\mu, 2\mu]$. Each agent stores the four vectors restricted to its own rank's group ($4 s(j) \le 8\mu \le \rho+7$ bits), executing pairwise checks and vector updates only on same-group interactions while running local (diagonal) checks on every interaction. Let $m_j$ denote the number of agents whose rank lies in group $j$, and let $\mat{P}_j, \mat{X}_j, \mat{W}_j, \mat{Y}_j, \mat{Z}_j \in \F_2^{m_j \times s(j)}$ be the group-$j$ matrices with error matrices $\mat{H}_j := \mat{X}_j\mat{W}_j^\top + \mat{I}_{m_j}$ and $\mat{D}_j := \mat{Y}_j\mat{P}_j^\top + \mat{X}_j\mat{Z}_j^\top$ (where $\mat{I}_{m_j}$ is the $m_j \times m_j$ identity matrix). If some group has $m_j > s(j)$, then $m_j > \mu = \Omega(\rho)$ and $\mat{H}_j \neq \mat{0}$ holds automatically regardless of the initial state (since $\rank(\mat{X}_j\mat{W}_j^\top) \le s(j) < m_j = \rank(\mat{I}_{m_j})$); otherwise, every group satisfies $m_j = s(j) = \Theta(\rho)$, and any duplicated rank or inconsistent state is detected within the corresponding group. For $m_j\ge 2$, measure local parallel time by the number of internal interactions divided by $m_j$. The two layers detect an error in the selected group in $O(\log m_j)$ expected local parallel time and $O(\log n)$ local parallel time w.h.p. If $m_j=1$, a nonzero error matrix is detected by the sole agent’s local check at its next interaction, unless a reset occurs earlier. Since each global interaction pairs two agents within group $j$ with probability $\frac{m_j(m_j-1)}{n(n-1)}$, converting local to global time yields $O(n/\rho \cdot \log \rho)$ expected and $O(n/\rho \cdot \log n)$ w.h.p.\ global parallel time (Figure~\ref{fig:verif-arch}, proved in Section~\ref{sec:verification}). Initialization also supports asynchronous entry from ranking without false resets.

\subsection{Ranking, Resetting, and Stabilization}\label{sec:outline-reset}

For the ranking phase (Section~\ref{sec:ranking}), we run a polynomial-state subprotocol \proc{Sublinear\-Ranking} (based on~\cite{Sud26}) when $\rho^2 \le n$---which suffices because $\sqrt{n}\log n = O(n/\rho \cdot \log \rho)$---and a $2^{\rho+O(\log n)}$-state subprotocol \proc{Fast\-Ranking} (adapting~\cite{ABF+25}) when $\rho^2 > n$. In both regimes, a per-agent fallback timer forces every agent to enter $\role{Verification}$ within $O(n/\rho \cdot \log \rho)$ parallel time w.h.p.\ even if ranking fails, absent additional resets. For the resetting phase (Section~\ref{sec:resetting}), we use the $O(\log^2 n)$-state \proc{Propagate\-Reset} protocol~\cite{BCC+21}, which maintains two $\Theta(\log n)$-range timers per agent: a reset counter $\var{resetcount} \in \{0,\dots,R_{\max}\}$ and a delay timer $\var{delaytimer} \in \{0,\dots,D_{\max}\}$. We call a configuration \emph{partially triggered} if some agent has $\var{resetcount} = R_{\max}$, \emph{dormant} if all agents are in $\role{Resetting}$ with $\var{resetcount} = 0$, and \emph{awakening} when the first agent(s) leave a dormant configuration to enter $\role{Ranking}$ via an initialization procedure (specified in Section~\ref{sec:resetting}). Combining the three phases (Section~\ref{sec:mainproof}), the population reaches a safe verification configuration (with pairwise distinct ranks and zero error matrices) in $O(n/\rho \cdot \log n)$ parallel time w.h.p.\ via a union bound and in $O(n/\rho \cdot \log \rho)$ expected parallel time via Markov's inequality over constant-probability epochs.

\section{Verification Phase}\label{sec:verification}

We present $\proc{Verification}$ (Algorithm~\ref{alg:verification}) and prove its space, closure, initialization, and detection bounds.

\subsection{Protocol Description and Matrix Representation}\label{sec:verif-desc}

\paragraph{Rank partitioning and agent states.}
Set $\mu = \lceil \rho/8 \rceil$ and $k_{\mathrm{grp}} = \lfloor n/\mu \rfloor$. Partition $\{1, \dots, n\}$ into $k_{\mathrm{grp}}$ consecutive groups of sizes $s(j) = \lfloor n/k_{\mathrm{grp}} \rfloor + 1$ for $j \le n \bmod k_{\mathrm{grp}}$ and $s(j) = \lfloor n/k_{\mathrm{grp}} \rfloor$ otherwise; then $\mu \le s(j) \le 2\mu$ and $\sum_{j=1}^{k_{\mathrm{grp}}} s(j) = n$. For each valid rank $r \in \{1, \dots, n\}$, let $h(r) \in \{1, \dots, k_{\mathrm{grp}}\}$ be its group index and $q(r) \in \{1, \dots, s(h(r))\}$ its in-group position (from $1$). Each agent $a$ in role $\role{Verification}$ with a valid rank ($a.\var{rank} \neq \bot$) stores four row vectors $a.\vecb{x}, a.\vecb{w}, a.\vecb{y}, a.\vecb{z} \in \F_2^{s(h(a.\var{rank}))}$ (all arithmetic and inner products $\ip{\cdot}{\cdot}$ are over $\F_2$; $\vecb{e}_q$ is the $q$-th standard basis vector); the invalid-rank case $a.\var{rank} = \bot$ is a single state with no vectors. Executing $\proc{InitializeVerification}(a)$ (Algorithm~\ref{alg:verification}, Lines~1--7) sets $a.\var{role} \leftarrow \role{Verification}$ and, if $a.\var{rank} \neq \bot$, sets $a.\vecb{x} \gets a.\vecb{w} \gets \vecb{e}_{q(a.\var{rank})}$ and $a.\vecb{y} \gets a.\vecb{z} \gets \vecb{0}$.

\begin{algorithm}[!t]
\caption{$\proc{Verification}(a_0, a_1)$}
\label{alg:verification}
\Fn{$\proc{InitializeVerification}(a)$}{
  $a.\var{role} \leftarrow \role{Verification}$\;
  \If{$a.\var{rank} \neq \bot$}{
    $a.\vecb{x} \leftarrow \vecb{e}_{q(a.\var{rank})}$\;
    $a.\vecb{w} \leftarrow \vecb{e}_{q(a.\var{rank})}$\;
    $a.\vecb{y} \leftarrow \vecb{0}$\;
    $a.\vecb{z} \leftarrow \vecb{0}$\;
  }
}
\Fn{$\proc{TriggerReset}()$}{
  $a_0.\var{role} \leftarrow a_1.\var{role} \leftarrow \role{Resetting}$\;
  $a_0.\var{resetcount} \leftarrow a_1.\var{resetcount} \leftarrow R_{\max}$\;
  $a_0.\var{delaytimer} \leftarrow a_1.\var{delaytimer} \leftarrow D_{\max}$\;
}
\tcp{Part 1: Local (diagonal) checks, executed regardless of partner's role or group}
\ForEach{$i \in \{0, 1\}$ with $a_i.\var{role} = \role{Verification}$}{
  \If{$a_i.\var{rank} = \bot$}{
    Execute $\proc{TriggerReset}()$\;
    \KwRet\;
  }
  \If{$\ip{a_i.\vecb{x}}{a_i.\vecb{w}} \neq 1 \lor a_i.\vecb{y}[q(a_i.\var{rank})] \neq \ip{a_i.\vecb{x}}{a_i.\vecb{z}}$}{
    Execute $\proc{TriggerReset}()$\;
    \KwRet\;
  }
}
\If{$\exists i \in \{0, 1\} : a_i.\var{role} \neq \role{Verification}$}{
  \KwRet\;
}
\If{$h(a_0.\var{rank}) \neq h(a_1.\var{rank})$}{
  \KwRet\;
}
\tcp{Part 2: Pairwise (off-diagonal and direct-collision) checks within the same group}
\If{$a_0.\var{rank} = a_1.\var{rank} \lor \exists i \in \{0, 1\} : \bigl(\ip{a_i.\vecb{x}}{a_{1-i}.\vecb{w}} \neq 0 \lor a_i.\vecb{y}[q(a_{1-i}.\var{rank})] \neq \ip{a_i.\vecb{x}}{a_{1-i}.\vecb{z}}\bigr)$}{
  Execute $\proc{TriggerReset}()$\;
  \KwRet\;
}
\tcp{Part 3: Row updates ($\mat{X}'\gets\mat{A}\mat{X}$, $\mat{W}'\gets\mat{A}^\top\mat{W}$, $\mat{Y}'\gets\mat{A}\mat{Y}+\mat{B}\mat{P}$, $\mat{Z}'\gets\mat{Z}+\mat{B}\mat{W}'$)}
$a_0.\vecb{x} \leftarrow a_0.\vecb{x} + a_1.\vecb{x}$\;
$a_0.\vecb{y} \leftarrow a_0.\vecb{y} + a_1.\vecb{y}$\;
$a_1.\vecb{w} \leftarrow a_0.\vecb{w} + a_1.\vecb{w}$\;
\ForEach{$i \in \{0, 1\}$}{
  $a_i.\vecb{y}[q(a_i.\var{rank})] \leftarrow a_i.\vecb{y}[q(a_i.\var{rank})] + 1$\;
  $a_i.\vecb{z} \leftarrow a_i.\vecb{z} + a_i.\vecb{w}$\tcp*{uses updated $a_1.\vecb{w}$ from Line~28}
}
\end{algorithm}

\paragraph{Group-level matrix notation.}
Fix a configuration $C$ where all agents are in role $\role{Verification}$ with valid ranks. For each group $j \in \{1, \dots, k_{\mathrm{grp}}\}$, let $V_j := \{v \in V : h(C(v).\var{rank}) = j\}$ and $m_j := |V_j|$. Stack the vectors of agents $u \in V_j$ as rows of five $m_j \times s(j)$ matrices $\mat{P}_j, \mat{X}_j, \mat{W}_j, \mat{Y}_j, \mat{Z}_j \in \F_2^{m_j \times s(j)}$, where row $u$ of $\mat{P}_j$ is $\vecb{e}_{q(C(u).\var{rank})}$ (i.e., $(\mat{P}_j\mat{P}_j^\top)_{u,v} = 1 \iff u.\var{rank} = v.\var{rank}$) and row $u$ of $\mat{X}_j, \mat{W}_j, \mat{Y}_j, \mat{Z}_j$ is $\vecb{x}_u, \vecb{w}_u, \vecb{y}_u, \vecb{z}_u$. Define the $m_j \times m_j$ \emph{error matrices}
$\mat{H}_j := \mat{X}_j \mat{W}_j^\top + \mat{I}_{m_j}, \mat{D}_j := \mat{Y}_j \mat{P}_j^\top + \mat{X}_j \mat{Z}_j^\top.$
For $u, v \in V_j$, let $\mat{E}_{u,v}^{(j)} \in \F_2^{m_j \times m_j}$ have a single $1$ at $(u,v)$ and $0$s elsewhere; for distinct interacting endpoints $u, v \in V_j$, set $\mat{A}_j := \mat{I}_{m_j} + \mat{E}_{u,v}^{(j)}$ and $\mat{B}_j := \mat{E}_{u,u}^{(j)} + \mat{E}_{v,v}^{(j)}$. By entrywise inspection of Algorithm~\ref{alg:verification}:
\begin{itemize}
  \item Agent $u$'s local check (Line~16, run regardless of the partner's role or group) passes iff $(\mat{H}_j)_{u,u} = 0$ and $(\mat{D}_j)_{u,u} = 0$.
  \item For distinct $u, v \in V_j$, the pairwise check (Line~23) passes iff $u.\var{rank} \neq v.\var{rank}$ and $(\mat{H}_j)_{u,v} = (\mat{H}_j)_{v,u} = (\mat{D}_j)_{u,v} = (\mat{D}_j)_{v,u} = 0$.
  \item When an interaction with initiator $u$ and responder $v$ passes all checks, Lines~26--31 apply
  \begin{equation}\label{eq:matrix-updates}
    \mat{X}'_j \gets \mat{A}_j \mat{X}_j, \quad
    \mat{W}'_j \gets \mat{A}_j^\top \mat{W}_j, \quad
    \mat{Y}'_j \gets \mat{A}_j \mat{Y}_j + \mat{B}_j \mat{P}_j, \quad
    \mat{Z}'_j \gets \mat{Z}_j + \mat{B}_j \mat{W}'_j,
  \end{equation}
  while leaving all other groups unchanged.
\end{itemize}

\subsection{State Complexity and Algebraic Invariants}\label{sec:verif-invariants}

\begin{lemma}[Number of states]\label{lem:verif-states}
Excluding $\var{role}$ and $\var{rank}$, each agent uses at most $2^{\rho + O(1)}$ auxiliary states for any integer $2 \le \rho \le n$.
\end{lemma}

\begin{proof}
For a valid rank, the four binary vectors have length $s(h(a.\var{rank})) \le 2\mu$, giving at most $2^{8\mu}$ values; since $\mu = \lceil \rho/8 \rceil$ satisfies $8\mu \le \rho + 7$, this is $2^{\rho + O(1)}$. The case $a.\var{rank} = \bot$ adds one state.
\end{proof}

\begin{proposition}[Transition identities]\label{prop:transitions}
If an interaction $(u, v)$ in $V_j$ ($u \neq v$) passes all checks in Algorithm~\ref{alg:verification}, then
\begin{equation}\label{eq:HD-update}
  \mat{H}'_j = \mat{A}_j \mat{H}_j \mat{A}_j, \qquad
  \mat{D}'_j = \mat{A}_j \mat{D}_j + \mat{B}_j \mat{P}_j \mat{P}_j^\top + (\mat{I}_{m_j} + \mat{H}'_j)\mat{B}_j.
\end{equation}
In particular, whenever $\mat{H}_j = \mat{0}$, we have $\mat{H}'_j = \mat{0}$ and
\begin{equation}\label{eq:D-update-H0}
  \mat{D}'_j = \mat{A}_j \mat{D}_j + \mat{B}_j (\mat{P}_j \mat{P}_j^\top + \mat{I}_{m_j}).
\end{equation}
\end{proposition}

\begin{proof}
Since $u \neq v$, $(\mat{E}_{u,v}^{(j)})^2 = \mat{0}$ and thus $\mat{A}_j^2 = \mat{I}_{m_j}$ over $\F_2$. By~\eqref{eq:matrix-updates}, $\mat{H}'_j = \mat{A}_j \mat{X}_j \mat{W}_j^\top \mat{A}_j + \mat{I}_{m_j} = \mat{A}_j (\mat{I}_{m_j} + \mat{H}_j) \mat{A}_j + \mat{I}_{m_j} = \mat{A}_j \mat{H}_j \mat{A}_j.$
For $\mat{D}'_j$, using $\mat{B}_j^\top = \mat{B}_j$ and $\mat{X}'_j (\mat{W}'_j)^\top = \mat{I}_{m_j} + \mat{H}'_j$,
$  \mat{D}'_j
  = (\mat{A}_j \mat{Y}_j + \mat{B}_j \mat{P}_j)\mat{P}_j^\top + \mat{A}_j \mat{X}_j (\mat{Z}_j + \mat{B}_j \mat{W}'_j)^\top
  = \mat{A}_j (\mat{Y}_j \mat{P}_j^\top + \mat{X}_j \mat{Z}_j^\top) + \mat{B}_j \mat{P}_j \mat{P}_j^\top + \mat{X}'_j (\mat{W}'_j)^\top \mat{B}_j
  = \mat{A}_j \mat{D}_j + \mat{B}_j \mat{P}_j \mat{P}_j^\top + (\mat{I}_{m_j} + \mat{H}'_j)\mat{B}_j.$
Setting $\mat{H}_j = \mat{0}$ gives $\mat{H}'_j = \mat{0}$ and $\mat{I}_{m_j}\mat{B}_j = \mat{B}_j\mat{I}_{m_j}$, yielding~\eqref{eq:D-update-H0}.
\end{proof}

\begin{definition}[Set of safe configurations]\label{def:Ssafe}
Let $\Ssafe$ be the set of configurations in which all agents are in role $\role{Verification}$, their ranks are pairwise distinct elements of $\{1, \dots, n\}$, and $\mat{H}_j = \mat{D}_j = \mat{0}$ for every $j \in \{1, \dots, k_{\mathrm{grp}}\}$.
\end{definition}

\begin{lemma}[Closure]\label{lem:closure}
The set $\Ssafe$ is closed under every interaction, and every configuration $C \in \Ssafe$ is safe.
\end{lemma}

\begin{proof}
In $C \in \Ssafe$, every group has $m_j = s(j)$, $\mat{P}_j \mat{P}_j^\top = \mat{I}_{m_j}$, and $\mat{H}_j = \mat{D}_j = \mat{0}$, so all checks pass. Cross-group interactions leave all vectors unchanged, and within-group interactions give $\mat{H}'_j = \mat{0}$ and $\mat{D}'_j = \mat{A}_j\mat{0} + \mat{B}_j(\mat{I}_{m_j} + \mat{I}_{m_j}) = \mat{0}$ by Proposition~\ref{prop:transitions}. Roles and ranks never change, so $C$ is safe.
\end{proof}

\begin{lemma}[Asynchronous initialization]\label{lem:async-init}
Suppose initially no agent is in role $\role{Verification}$. If each agent enters this role once via \proc{Initialize\-Verification} with a valid rank distinct from all previously entered agents, and no procedure other than $\proc{Verification}$ subsequently modifies its role, rank, or vectors, then no verification interaction triggers a reset, and the configuration belongs to $\Ssafe$ once all agents have entered $\role{Verification}$.
\end{lemma}

\begin{proof}
For each group $j$, let $U_j \subseteq V$ be the set of agents currently in $\role{Verification}$ with ranks in group $j$, and let $J_j = \{q(a.\var{rank}) : a \in U_j\}$. Restrict group $j$'s matrices to rows in $U_j$ ($\mat{P}_j^U, \mat{X}_j^U, \mat{W}_j^U, \mat{Y}_j^U, \mat{Z}_j^U \in \F_2^{|U_j| \times s(j)}$), and set $\mat{H}_j^U := \mat{X}_j^U (\mat{W}_j^U)^\top + \mat{I}_{|U_j|}$ and $\mat{D}_j^U := \mat{Y}_j^U (\mat{P}_j^U)^\top + \mat{X}_j^U (\mat{Z}_j^U)^\top$. We maintain by induction two invariants for every $j$: \textbf{(I1)}~$\mat{H}_j^U = \mat{D}_j^U = \mat{0}$; and \textbf{(I2)}~for all $u \in U_j$ and $c \notin J_j$, $\vecb{x}_u[c] = \vecb{w}_u[c] = \vecb{y}_u[c] = \vecb{z}_u[c] = 0$. Both hold vacuously when $U_j = \emptyset$.
\begin{itemize}
  \item \emph{Verification interaction.} If either endpoint is outside $\role{Verification}$ or they lie in different groups, local checks pass by~(I1) and no vectors change. If both belong to $U_j$, (I1) ensures all checks pass, distinct ranks give $\mat{P}_j^U(\mat{P}_j^U)^\top = \mat{I}_{|U_j|}$, and Proposition~\ref{prop:transitions} preserves~(I1). Invariant~(I2) is preserved because updates only combine vectors supported on $J_j$ and basis vectors $\vecb{e}_{q(a.\var{rank})}$ with $q(a.\var{rank}) \in J_j$.
  \item \emph{New entry into $\role{Verification}$.} When $a$ executes $\proc{InitializeVerification}(a)$ with $j = h(a.\var{rank})$ and $k = q(a.\var{rank}) \notin J_j$, it sets $\vecb{x}_a \gets \vecb{w}_a \gets \vecb{e}_k$ and $\vecb{y}_a \gets \vecb{z}_a \gets \vecb{0}$. For every $u \in U_j$,
    $(\mat{H}_j^U)_{u,a} = \vecb{x}_u[k], 
    (\mat{H}_j^U)_{a,u} = \vecb{w}_u[k], 
    (\mat{D}_j^U)_{u,a} = \vecb{y}_u[k], 
    (\mat{D}_j^U)_{a,u} = \vecb{z}_u[k]$,
  all of which are $0$ by~(I2), while $(\mat{H}_j^U)_{a,a} = \ip{\vecb{e}_k}{\vecb{e}_k}+1 = 0$ and $(\mat{D}_j^U)_{a,a} = 0$. Thus~(I1) and~(I2) hold for $U_j \cup \{a\}$ and $J_j \cup \{k\}$.
\end{itemize}
Hence no reset is triggered, and once all agents enter $\role{Verification}$, $U_j = V_j$ and $\mat{H}_j = \mat{D}_j = \mat{0}$ for all $j$.
\end{proof}

\subsection{Detection Time Analysis}\label{sec:verif-time}

An agent in $\role{Verification}$ with $a.\var{rank} = \bot$ triggers a reset at its next interaction ($O(1)$ expected, $O(\log n)$ w.h.p.\ parallel time). Assume henceforth that all agents are in $\role{Verification}$ with valid ranks, so $\{V_j\}$ stays fixed until the first reset. For a group $j$ with $m_j \ge 2$, an \emph{internal interaction} pairs two distinct agents in $V_j$ (uniform over the $m_j(m_j-1)$ ordered pairs); external interactions leave group $j$'s matrices unchanged and can only hasten detection via local checks. Define \emph{local parallel time} in $V_j$ as internal interactions divided by $m_j$. In each local proof, $t \in \N_0$ indexes internal interactions in $V_j$, with filtration $(\mathcal{F}_t)_{t \ge 0}$.

\begin{lemma}[Multiplicative potential drift]\label{lem:drift-helper}
Let $\tau \in \N_0 \cup \{\infty\}$ be a stopping time for $(\mathcal{F}_t)_{t \ge 0}$, and let $(\Phi_t)_{t \ge 0}$ be an adapted nonnegative process with $\Phi_0 \le \Phi_{\max}$ ($\Phi_{\max} \ge 1$), $\Phi_t \ge 1$ for $t < \tau$, $\Phi_t = 0$ for $t \ge \tau$, and $\E[\Phi_{t+1} \mid \mathcal{F}_t] \le (1 - \alpha/m)\Phi_t$ for all $t \ge 0$ (where $\alpha \in (0,1]$ is a constant and $m \ge 2$). Then $\Prb(\tau > t) \le \Phi_{\max} e^{-\alpha t/m}$ for all $t \ge 0$. In particular, if $\Phi_{\max} = O(\sqrt{m})$ and $m \le n$, then $\E[\tau] = O(m \log m)$ and $\tau = O(m \log n)$ with probability $1 - O(1/n)$.
\end{lemma}

\begin{proof}
Iterating the drift bound and applying Markov's inequality to $\mathbf{1}_{\{\tau > t\}} \le \Phi_t$ gives $\Prb(\tau > t) \le \E[\Phi_t] \le (1-\alpha/m)^t \E[\Phi_0] \le \Phi_{\max} e^{-\alpha t/m}$. Setting $t_0 = \lceil (m/\alpha)\ln \Phi_{\max} \rceil$ (so $\Phi_{\max} e^{-\alpha t_0/m} \le 1$) yields $\E[\tau] = \sum_{t=0}^\infty \Prb(\tau > t) \le t_0 + \sum_{k=0}^\infty e^{-\alpha k/m} = t_0 + \frac{1}{1 - e^{-\alpha/m}} = O\bigl(\frac{m}{\alpha}(1 + \ln \Phi_{\max})\bigr)$, which is $O(m \log m)$ when $\Phi_{\max} = O(\sqrt{m})$ and $\alpha = \Theta(1)$. Taking $t = \lceil (m/\alpha)(\ln \Phi_{\max} + \ln n) \rceil = O(m \log n)$ gives $\Prb(\tau > t) \le 1/n$.
\end{proof}

\begin{lemma}[Local detection when $\mat{H}_j \neq \mat{0}$]\label{lem:detect-H}
Starting from any configuration in which all agents are in role $\role{Verification}$ with valid ranks and $\mat{H}_j \neq \mat{0}$ for a group $j$ with $m_j \ge 2$, $\proc{TriggerReset}$ is executed within $O(\log m_j)$ expected local parallel time and $O(\log n)$ local parallel time w.h.p.
\end{lemma}

\begin{proof}
Write $m = m_j$ and $\mat{H} = \mat{H}_j$. Until a reset, $\mat{H}' = \mat{A}_j \mat{H} \mat{A}_j$ (Proposition~\ref{prop:transitions}), so $\mat{H}$ stays nonzero because $\mat{A}_j$ is invertible. If $2 \le m < 32$, since $\mat{H} \neq \mat{0}$, some entry $\mat{H}_{u,v} = 1$ is tested with probability at least $\frac{2}{m(m-1)} \ge \frac{2}{31 \cdot 30} = \Omega(1)$ per internal interaction. Thus, the number of internal interactions until a reset is dominated by a geometric random variable with constant success probability, giving $O(1)$ in expectation and $O(\log n)$ w.h.p.; dividing by $m$ (with $m \ge 2$, so $O(1/m) = O(\log m)$ and $O((\log n)/m) = O(\log n)$) yields both local parallel time bounds.

Assume henceforth $m \ge 32$, set $M = \lfloor m/16 \rfloor$ ($M \ge 2$ and $M \ge m/32$), and let $\ell \in \{1, \dots, m\}$ be the number of nonzero rows of $\mat{H}$. On an internal interaction $(u, v)$ that passes all checks, right multiplication $\mat{H} \mapsto \mat{H}\mat{A}_j$ applies an invertible linear map to each row independently (preserving which rows are zero), and left multiplication by $\mat{A}_j$ adds row $v$ of $\mat{H}\mat{A}_j$ to row $u$. Thus $\ell$ changes by at most $1$:
\begin{itemize}
  \item If row $u$ is zero and row $v$ is nonzero, $\ell$ increases by $1$ (or a reset occurs); this has probability $p_+ = \frac{\ell(m-\ell)}{m(m-1)}$.
  \item Decreasing $\ell$ requires both $u$ and $v$ to have nonzero rows, which has probability at most $p_- = \frac{\ell(\ell-1)}{m(m-1)}$ (with $p_- = 0$ when $\ell = 1$).
  \item If some diagonal entry $\mat{H}_{u,u} = 1$, any interaction involving $u$ resets (probability $\frac{2}{m} \ge \frac{\ell}{m(m-1)}$); otherwise each of the $\ell$ nonzero rows has a nonzero off-diagonal entry, and since each unordered pair covers at most two rows, at least $\ell/2$ unordered ($\ell$ ordered) pairs reset. Thus the reset probability is at least $p_{\mathrm{det}} = \frac{\ell}{m(m-1)}$.
\end{itemize}
Define $\Phi := \max\{1, \sqrt{M/\ell}\}$ prior to a reset and $\Phi = 0$ thereafter ($\Phi_0 \le \sqrt{m}$). We use the two elementary bounds (verified by squaring):
\begin{equation}\label{eq:sqrt-bounds}
  1 - \sqrt{\frac{\ell}{\ell+1}} \ge \frac{1}{4\ell} \quad (\ell \ge 1),
  \qquad
  \sqrt{\frac{\ell}{\ell-1}} - 1 \le \frac{1}{2(\ell-1)} \quad (\ell \ge 2).
\end{equation}
We verify $\E[\Phi_t - \Phi_{t+1} \mid \mathcal{F}_t] \ge \frac{1}{64m}\Phi_t$ across all three regimes:
\begin{itemize}
  \item \emph{$1 \le \ell < M$ ($\Phi_t = \sqrt{M/\ell}$).} Increasing $\ell$ (or resetting, prob.\ $p_+$) drops $\Phi$ by at least $\Phi_t/(4\ell)$; decreasing $\ell$ (prob.\ $\le p_-$, absent if $\ell=1$) raises $\Phi$ by at most $\Phi_t/(2(\ell-1))$. Hence
  $\E[\Phi_t - \Phi_{t+1} \mid \mathcal{F}_t]
    \ge \frac{m - 3\ell}{4m(m-1)}\Phi_t
    \ge \frac{13m/16}{4m(m-1)}\Phi_t
    > \frac{1}{64m}\Phi_t.$
  \item \emph{$\ell = M$ ($\Phi_t = 1$).} Resetting (prob.\ $\ge \frac{M}{m(m-1)}$) drops $\Phi$ by $1$, while decreasing to $M-1$ (prob.\ $\le \frac{M(M-1)}{m(m-1)}$) raises $\Phi$ by at most $\frac{1}{2(M-1)}$ by~\eqref{eq:sqrt-bounds}. Since $M \ge m/32$,
  $\E[\Phi_t - \Phi_{t+1} \mid \mathcal{F}_t]
    \ge \frac{M}{m(m-1)} - \frac{M(M-1)}{m(m-1)}\cdot\frac{1}{2(M-1)}
    = \frac{M}{2m(m-1)} \ge \frac{1}{64m}\Phi_t.$
  \item \emph{$\ell > M$ ($\Phi_t = 1$).} Since $\ell$ changes by at most $1$, $\Phi_{t+1} \le 1$ always, while a reset occurs with probability at least $p_{\mathrm{det}} \ge \frac{M}{m(m-1)} \ge \frac{1}{64m}$.
\end{itemize}
Applying Lemma~\ref{lem:drift-helper} with $\alpha = 1/64$, $\Phi_{\max} = \sqrt{m}$ and dividing by $m$ completes the proof.
\end{proof}

\begin{lemma}[Local detection when $\mat{D}_j \neq \mat{0}$]\label{lem:detect-D}
Starting from any configuration in which all agents are in role $\role{Verification}$ with valid ranks and $\mat{D}_j \neq \mat{0}$ for a group $j$ with $m_j \ge 2$, $\proc{TriggerReset}$ is executed within $O(\log m_j)$ expected local parallel time and $O(\log n)$ local parallel time w.h.p.
\end{lemma}

\begin{proof}
Write $m = m_j$. If $\mat{H}_j \neq \mat{0}$, apply Lemma~\ref{lem:detect-H}; assume henceforth $\mat{H}_j = \mat{0}$ (preserved until a reset), so~\eqref{eq:D-update-H0} gives $\mat{D}'_j = \mat{A}_j \mat{D}_j + \mat{B}_j(\mat{P}_j \mat{P}_j^\top + \mat{I}_m)$.
\begin{itemize}
  \item \emph{Small groups ($2 \le m < 1024$).} If any two agents in $V_j$ share a rank, they meet and reset with probability $\ge \frac{2}{m(m-1)} = \Omega(1)$ per step; otherwise $\mat{P}_j\mat{P}_j^\top = \mat{I}_m$, so $\mat{D}'_j = \mat{A}_j\mat{D}_j$ stays nonzero and a nonzero entry is tested with probability $\ge \frac{2}{m(m-1)} = \Omega(1)$.
  \item \emph{Frequent collisions ($m \ge 1024$ and some rank appears $\ge \sqrt{m}$ times in $V_j$).} Two agents with that rank meet with probability $\ge \frac{\sqrt{m}(\sqrt{m}-1)}{m(m-1)} = \Omega(1/m)$ per internal interaction, giving $O(1)$ expected and $O(\log n)$ w.h.p.\ local parallel time.
\end{itemize}
Hereafter, we consider the case where $m \ge 1024$ and every rank occurs strictly fewer than $\sqrt{m}$ times in $V_j$.

Pick $r \in V_j$ whose column $\boldsymbol{\epsilon} \in \F_2^m$ of $\mat{D}_j$ is nonzero ($\epsilon_a = (\mat{D}_j)_{a,r}$). Let $S := \{a \in V_j \setminus \{r\} : a.\var{rank} = r.\var{rank}\}$ with $|S| < \sqrt{m}$. Because column $r$ of $\mat{P}_j\mat{P}_j^\top + \mat{I}_m$ has $1$s precisely on $S$, an internal interaction $(u,v)$ passing all checks updates $\boldsymbol{\epsilon}$ by
\begin{equation}\label{eq:col-update}
  \boldsymbol{\epsilon}' \gets \mat{A}_j \boldsymbol{\epsilon} + \sum_{x \in \{u,v\} \cap S} \vecb{e}_x
\end{equation}
(that is, initiator $u$ adds $\epsilon_v$ to $\epsilon_u$, and then $\epsilon_u$ is flipped if $u \in S$ and $\epsilon_v$ is flipped if $v \in S$). Let $\ell := |\{a \in V_j \setminus S : \epsilon_a = 1\}|$ be the number of nonzero entries outside $S$ (note $r \in V_j \setminus S$); since $\mat{A}_j \boldsymbol{\epsilon}$ alters only entry $u$ and the summation term alters only entries in $S$, $\ell$ changes by at most $1$ per interaction. Set $M = \lfloor m/32 \rfloor$, so $M \ge 32$, $M \ge m/64$, and $|S| \le M$.

If $|S| = 0$, then the update $\boldsymbol{\epsilon}' = \mat{A}_j \boldsymbol{\epsilon}$ keeps $\boldsymbol{\epsilon}$ nonzero, so $\ell \ge 1$ always. If $|S| > 0$, fix an arbitrary $b \in S$ and let $e := \epsilon_b \in \{0,1\}$. Before a reset, define
$\Phi := \max\{1,\sqrt{M/\ell}\}$ if $\ell \ge 1$, $\Phi := \frac{9}{4}\sqrt{M}$ if $\ell = 0$, $|S| > 0$, and $e = 1$, and $\Phi := 3\sqrt{M}$ if $\ell = 0$, $|S| > 0$, and $e = 0$, and set $\Phi = 0$ after a reset ($\Phi_0 \le 3\sqrt{m}$ and $\Phi_t \ge 1$ prior to a reset). Partition $V_j \setminus S$ into $U_1 := \{a \in V_j \setminus S : \epsilon_a = 1\}$ (size $\ell$) and $U_0 := \{a \in V_j \setminus S : \epsilon_a = 0\}$ (size $m - |S| - \ell$). We verify $\E[\Phi_t - \Phi_{t+1} \mid \mathcal{F}_t] \ge \frac{1}{128m}\Phi_t$ in all five cases:
\begin{itemize}
  \item \emph{Case 1: $\ell = 0$ (hence $|S| > 0$).} Let $W := V_j \setminus (S \cup \{r\})$, with $|W| = m - |S| - 1 \ge m/2$. Table~\ref{tab:ell0-transitions} enumerates all transitions from~\eqref{eq:col-update}. When $e = 0$ ($\Phi_t = 3\sqrt{M}$, the maximum possible value), $\E[\Phi_t - \Phi_{t+1} \mid \mathcal{F}_t] \ge \frac{2|W|}{m(m-1)}\cdot\frac{3}{4}\sqrt{M} = \frac{|W|}{2m(m-1)}\Phi_t \ge \frac{1}{4(m-1)}\Phi_t$. When $e = 1$ ($\Phi_t = \frac{9}{4}\sqrt{M}$), $\E[\Phi_t - \Phi_{t+1} \mid \mathcal{F}_t] \ge \frac{|W|}{m(m-1)}\bigl(\frac{5}{4} - \frac{3}{4}\bigr)\sqrt{M} = \frac{2|W|}{9m(m-1)}\Phi_t \ge \frac{1}{9(m-1)}\Phi_t$. Both exceed $\frac{1}{128m}\Phi_t$.
  \item \emph{Case 2: $\ell = 1$ ($\Phi_t = \sqrt{M}$).} Increasing to $\ell = 2$ (or resetting) has probability at least $\beta_1 = \frac{m-|S|-1}{m(m-1)} \ge \frac{15}{16(m-1)}$ and drops $\Phi$ by at least $(1 - 1/\sqrt{2})\sqrt{M} \ge \frac{1}{4}\Phi_t$. Decreasing to $\ell = 0$ requires $|S| > 0$, initiator $u^* \in U_1$, and responder in $S$ (probability $\le \frac{|S|}{m(m-1)} \le \frac{1}{32(m-1)}$), raising $\Phi$ by at most $2\Phi_t$. Hence $\E[\Phi_t - \Phi_{t+1} \mid \mathcal{F}_t] \ge \bigl(\frac{15}{64(m-1)} - \frac{2}{32(m-1)}\bigr)\Phi_t = \frac{11}{64(m-1)}\Phi_t \ge \frac{1}{128m}\Phi_t$.
  \item \emph{Case 3: $2 \le \ell < M$ ($\Phi_t = \Phi(\ell) = \sqrt{M/\ell}$).} Choosing $u \in U_0, v \in U_1$ increases $\ell$ to $\ell+1$ (or resets) with probability $\beta_\ell = \frac{\ell(m-|S|-\ell)}{m(m-1)} \ge \frac{15\ell}{16(m-1)}$. Decreasing $\ell$ requires $u \in U_1$ and $v$ with $\epsilon_v = 1$ (at most $\ell - 1 + |S|$ choices), with probability at most $\delta_\ell = \frac{\ell(\ell-1+|S|)}{m(m-1)} \le \frac{\ell}{16(m-1)}$. Setting $\Delta_- = \Phi(\ell) - \Phi(\ell+1)$ and $\Delta_+ = \Phi(\ell-1) - \Phi(\ell)$,~\eqref{eq:sqrt-bounds} gives $\Delta_- \ge \frac{\Phi_t}{4\ell}$ and $\Delta_+ \le 3\Delta_-$ (for $\ell \ge 3$, $\frac{1}{2(\ell-1)} \le \frac{3}{4\ell}$; for $\ell=2$, $\frac{\sqrt{2}-1}{1-\sqrt{2/3}} < 2.26 < 3$). Thus
  $\E[\Phi_t - \Phi_{t+1} \mid \mathcal{F}_t]
    \ge (\beta_\ell - 3\delta_\ell)\Delta_-
    \ge \frac{12\ell}{16(m-1)}\cdot\frac{\Phi_t}{4\ell}
    = \frac{3}{16(m-1)}\Phi_t \ge \frac{1}{128m}\Phi_t.$
  \item \emph{Case 4: $\ell = M$ ($\Phi_t = 1$).} At least $\ell - 1 = M - 1$ agents $u \in U_1 \setminus \{r\}$ satisfy $(\mat{D}_j)_{u,r} = 1$; meeting $r$ in either orientation triggers a reset, so a reset occurs with probability $\ge \frac{2(M-1)}{m(m-1)}$. Decreasing to $M-1$ has probability $\le \frac{M(M-1+|S|)}{m(m-1)}$ and raises $\Phi$ by $\le \frac{1}{2(M-1)}$ by~\eqref{eq:sqrt-bounds}. Since $|S| \le M$ and $M \ge 32$, $\frac{M(M-1+|S|)}{2(M-1)} \le M + \frac{M}{2(M-1)} \le M+1$, so
  $\E[\Phi_t - \Phi_{t+1} \mid \mathcal{F}_t]
    \ge \frac{2(M-1) - (M+1)}{m(m-1)} = \frac{M-3}{m(m-1)} \ge \frac{M}{2m(m-1)} \ge \frac{1}{128m}\Phi_t.$
  \item \emph{Case 5: $\ell > M$ ($\Phi_t = 1$).} Since $\ell$ changes by at most $1$, $\Phi_{t+1} \le 1$ always. At least $\ell - 1 \ge M$ agents $u \in U_1 \setminus \{r\}$ satisfy $(\mat{D}_j)_{u,r} = 1$; meeting $r$ in either orientation triggers a reset, so $p_{\mathrm{det}} \ge \frac{2M}{m(m-1)} \ge \frac{1}{32m} > \frac{1}{128m}$.
\end{itemize}

\begin{table}[!htbp]
\centering
\caption{Regeneration transitions at $\ell = 0$ ($|S| > 0$) in Lemma~\ref{lem:detect-D}, for $w \in W = V_j \setminus (S \cup \{r\})$ ($|W| \ge m/2$). Interactions triggering a reset drop $\Phi$ to $0$ and only strengthen the drift.}
\label{tab:ell0-transitions}
\small
\begin{tabularx}{\linewidth}{@{}lccXc@{}}
\toprule
Current state & Ordered pair & Prob. & Result (if checks pass) & $\Phi_{t+1} - \Phi_t$ \\
\midrule
$\ell = 0,\ e = 0$ ($\Phi = 3\sqrt{M}$) & $(b, w)$ or $(w, b)$ & $\frac{2|W|}{m(m-1)}$ & $\ell' = 0,\ e' = 1$ & $-\frac{3}{4}\sqrt{M}$ \\
 & all other pairs & -- & $\Phi_{t+1} \le 3\sqrt{M}$ & $\le 0$ \\
\midrule
$\ell = 0,\ e = 1$ ($\Phi = \frac{9}{4}\sqrt{M}$) & $(w, b)$ & $\frac{|W|}{m(m-1)}$ & $\ell' = 1$ ($\epsilon'_w = 1$) & $-\frac{5}{4}\sqrt{M}$ \\
 & $(b, w)$ & $\frac{|W|}{m(m-1)}$ & $\ell' = 0,\ e' = 0$ & $+\frac{3}{4}\sqrt{M}$ \\
 & $(b, x)$ or $(x, b)$, $x \in S \cup \{r\}$ & -- & direct rank collision (reset) & $-\frac{9}{4}\sqrt{M}$ \\
 & pairs not involving $b$ & -- & $e' = 1$, $\ell' \in \{0, 1\}$ & $\le 0$ \\
\bottomrule
\end{tabularx}
\end{table}

Applying Lemma~\ref{lem:drift-helper} with $\alpha = 1/128$, $\Phi_{\max} = 3\sqrt{m}$ and dividing by $m$ completes the proof.
\end{proof}

\begin{lemma}[Global detection time]\label{lem:global-detection}
Suppose all agents are in role $\role{Verification}$ with valid ranks. If two agents share a rank, or if $\mat{H}_j \neq \mat{0}$ or $\mat{D}_j \neq \mat{0}$ for some $j$, then $\proc{TriggerReset}$ is executed within $O(n/\rho \cdot \log \rho)$ expected parallel time and $O(n/\rho \cdot \log n)$ parallel time w.h.p.
\end{lemma}

\begin{proof}
Recall $\mu \le s(j) \le 2\mu$ ($\mu = \lceil \rho/8 \rceil$) and $\sum_j m_j = \sum_j s(j) = n$. We first identify a relevant group $j$ of size $\Omega(\rho)$ and bound its local detection time:
\begin{itemize}
  \item \emph{Case 1: Some group is overcrowded ($m_j > s(j)$).} Since $\mat{X}_j, \mat{W}_j$ have $s(j)$ columns, $\rank(\mat{X}_j\mat{W}_j^\top) \le s(j) < m_j$, hence $\mat{H}_j \neq \mat{0}$. Here $m_j \ge \mu + 1 \ge 2$ and $m_j = \Omega(\rho)$, so Lemma~\ref{lem:detect-H} yields $O(\log m_j)$ expected and $O(\log n)$ w.h.p.\ local parallel time.
  \item \emph{Case 2: Balanced ($m_j = s(j) = \Theta(\rho)$ for all $j$), and some $\mat{H}_j \neq \mat{0}$ or $\mat{D}_j \neq \mat{0}$.} If $m_j = 1$ (only when $\rho \le 8$), the sole agent in $V_j$ fails its local check (Line~16) at its next global interaction, taking $O(1)$ expected and $O(\log n)$ w.h.p.\ global parallel time. If $m_j \ge 2$, Lemma~\ref{lem:detect-H} or~\ref{lem:detect-D} gives $O(\log m_j)$ expected and $O(\log n)$ w.h.p.\ local parallel time.
  \item \emph{Case 3: Balanced, $\mat{H}_j = \mat{D}_j = \mat{0}$ for all $j$, and some rank is duplicated in group $j$.} Let $R \subseteq V_j$ be the set of agents whose rank occurs at least twice ($|R| \ge 2$, $m_j \ge 2$). Until an interaction with an endpoint in $R$ occurs (or a reset is triggered earlier), the additive term $\mat{B}_j(\mat{P}_j\mat{P}_j^\top + \mat{I}_{m_j})$ in~\eqref{eq:D-update-H0} vanishes and thus $\mat{D}_j$ remains $\mat{0}$. Each internal interaction in $V_j$ involves an endpoint in $R$ with probability at least $2/m_j$, so the first such interaction occurs within $O(1)$ expected and $O(\log n)$ w.h.p.\ local parallel time; it either triggers a reset or sets $\mat{D}'_j = \mat{B}_j(\mat{P}_j\mat{P}_j^\top + \mat{I}_{m_j}) \neq \mat{0}$ (since the corresponding row of $\mat{P}_j\mat{P}_j^\top + \mat{I}_{m_j}$ is nonzero). Lemma~\ref{lem:detect-D} then adds $O(\log m_j)$ expected and $O(\log n)$ w.h.p.\ local parallel time.
\end{itemize}
To convert to global parallel time when $m_j \ge 2$ and $m_j = \Omega(\rho)$, note that each global interaction is internal to $V_j$ independently with probability $p_{\mathrm{int}} = \frac{m_j(m_j-1)}{n(n-1)}$. By Wald's identity, $O(m_j \log m_j)$ expected internal interactions correspond to $O\bigl(\frac{m_j \log m_j}{n \cdot p_{\mathrm{int}}}\bigr) = O\bigl(\frac{n-1}{m_j-1}\log m_j\bigr)$ expected global parallel time; since $x \mapsto \frac{\log x}{x-1}$ is decreasing for $x > 1$ and $m_j = \Omega(\rho)$, this is $O(n/\rho \cdot \log \rho)$ (even if $m_j \gg \rho$). For the w.h.p.\ bound, let $C m_j \log n$ internal interactions suffice with probability $1 - O(1/n)$. In $N = \Theta\bigl(\frac{n(n-1)}{m_j-1}\log n\bigr)$ global interactions, the expected number of internal interactions is $N p_{\mathrm{int}} = \Theta(m_j \log n)$; by a Chernoff bound, at least $C m_j \log n$ occur with probability $1 - O(1/n)$, giving $N/n = O(n/\rho \cdot \log n)$ global parallel time w.h.p.
\end{proof}

\section{Ranking Phase}\label{sec:ranking}

The ranking phase assigns distinct ranks in $\{1, \dots, n\}$ w.h.p.\ and enters $\role{Verification}$ (proved in Appendix~\ref{app:ranking}).

\paragraph{Sublinear ranking ($\rho^2 \le n$).}\label{sec:sublinear-ranking}
When $\rho^2 \le n$, we have $\sqrt{n}\log n = O(n/\rho \cdot \log \rho)$. Our subprotocol \proc{Sublinear\-Ranking} elects a unique temporary leader and runs Sudo's polynomial-state ranking protocol~\cite{Sud26} (with a minor boundary adjustment detailed in Appendix~\ref{app:sublinear-ranking}), after which every agent invokes \proc{Initialize\-Verification}.

\begin{lemma}[\proc{Sublinear\-Ranking} guarantees]\label{lem:sublinear-summary}
If $\rho^2 \le n$, from any dormant configuration, \proc{Sublinear\-Ranking} uses $n^{O(1)}$ states and ensures that all agents invoke \proc{Initialize\-Verification} with pairwise distinct ranks in $\{1, \dots, n\}$ within $O(\sqrt{n}\log n) = O(n/\rho \cdot \log n)$ parallel time w.h.p.
\end{lemma}

\paragraph{Fast ranking ($\rho^2 > n$).}\label{sec:fast-ranking}
When $\rho^2 > n$, we have $\log n < 2\log \rho$. While \cite{ABF+25} achieved $O(n/\rho \cdot \log n)$ ranking time using $2^{O(\rho \log n)}$ states, we redesign their protocol in \proc{Fast\-Ranking} to reduce the space complexity to $2^{\rho + O(\log n)}$ via three ideas: (i)~creating $\lceil n/2 \rceil$ distinct identifiers and capping each identifier's multiplicity at $3$ (since $3\lceil n/2 \rceil \ge n$), so every count fits in $2$ bits rather than $\Theta(\log n)$ bits; (ii)~partitioning the identifiers into $\Theta(\rho)$-sized groups and aggregating each group's counts in a single $(\rho + O(1))$-bit array; and (iii)~computing global ranks over $O(n/\rho)$ sequential turns that broadcast only a single scalar prefix sum in $\{0, \dots, n\}$ per turn. Concretely, \proc{Fast\-Ranking} proceeds in four timer-paced stages (whose correctness and time bounds are proved in Appendix~\ref{app:ranking}):
\begin{enumerate}
  \item \emph{Leader election and interval splitting ($O(\log n)$ time).} Agents begin in subrole $\role{Candidate}$, generate at most $\lceil 3\log_2 n \rceil$ random bits from interaction orientations, and propagate the largest observed value in a register $\var{randMax}$ until a per-agent timer $\var{waitTimer}$ (initialized to $t_w = \Theta(\log n)$) expires, electing a unique agent in subrole $\role{Sheriff}$ holding the interval $[1, \lceil n/2 \rceil]$ while all others enter subrole $\role{Recipient}$. Sheriffs recursively halve their intervals upon meeting $\role{Recipient}$s until a timer $\var{distTimer}$ (initialized to $t_d = \Theta(\log n)$) expires, producing $\lceil n/2 \rceil$ agents in subrole $\role{Deputy}$, each holding a distinct singleton identifier $i \in \{1, \dots, \lceil n/2 \rceil\}$.
  \item \emph{Bounded-multiplicity labeling ($O(\log n)$ time).} Each $\role{Deputy}$ holding identifier $i$ takes the label $(i, 1)$ and maintains a counter $c_i \in \{1, 2, 3\}$ (initialized to $1$). Whenever a deputy with $c_i < 3$ meets an unlabeled $\role{Recipient}$, it increments $c_i$ and assigns that recipient the label $(i, c_i)$. Since $3\lceil n/2 \rceil \ge n$, every agent receives a distinct label $(i, k)$ ($k \in \{1,2,3\}$) within $O(\log n)$ parallel time w.h.p.\ (proved in Appendix~\ref{app:ranking}).
  \item \emph{Group count gathering ($O(n/\rho \cdot \log n)$ time).} Set $\nu = \lceil \rho/4 \rceil$ and partition $\{1, \dots, \lceil n/2 \rceil\}$ into $g_{\mathrm{cnt}} = \lfloor \lceil n/2 \rceil / \nu \rfloor = O(n/\rho)$ consecutive groups of size in $[\nu, 2\nu-1]$. Each labeled agent maintains a $2\nu$-entry $2$-bit array $\var{channel} \in \{0,1,2,3\}^{2\nu}$ ($4\nu \le \rho+3$ bits, giving $2^{\rho+O(\log n)}$ total states) storing the counts of identifiers in its own group, along with a timer $\var{gatherTimer}$ initialized to $t_g = \Theta(n/\rho \cdot \log n)$ (newly labeled recipients copy their deputy's remaining $\var{gatherTimer}$). On same-group interactions, agents take the componentwise maximum of $\var{channel}$, while on any interaction between two $\role{Deputy}$ or $\role{Recipient}$ agents (including across different groups) they take the maximum of $\var{gatherTimer}$; within $t_g$ per-agent interactions (i.e., $O(n/\rho \cdot \log n)$ parallel time, or $O(n^2/\rho \cdot \log n)$ total interactions), every agent in each group $t \in \{1, \dots, g_{\mathrm{cnt}}\}$ learns the exact final counts $c_i$ of all identifiers in group~$t$ w.h.p.\ (proved in Appendix~\ref{app:ranking}).
  \item \emph{Prefix-sum accumulation ($O(n/\rho \cdot \log n)$ time).} Upon $\var{gatherTimer}$ expiring, agents enter subrole $\role{Accum}$ and process turns $t = 1, \dots, g_{\mathrm{cnt}}$ sequentially, each paced by a timer $\var{accumTimer}$ initialized to $t_a = \Theta(\log n)$ per-agent interactions (i.e., $O(\log n)$ parallel time), while storing the total count of previous groups in $\var{base}$ (initially $0$) and the running cumulative total in $\var{total}$. Throughout each turn, \var{base} remains unchanged. In turn $t$, each agent in group $t$ with label $(i,k)$ updates \var{total} to the maximum of its current value and $\var{base} + \sum_{j\in\text{group }t} c_j$, and computes its exact global rank $\var{base} + \sum_{j\in\text{group }t,\,j<i} c_j + k$ (summing only over identifiers $j<i$ within group $t$). Agents propagate \var{total} via pairwise maximum. When an agent advances to the next turn upon timer expiration, it sets \var{base} to its current \var{total}; when it adopts a later turn from another agent, it copies that agent's \var{base}. After turn $g_{\mathrm{cnt}}$, every agent invokes \proc{Initialize\-Verification}.
\end{enumerate}

\begin{lemma}[\proc{Fast\-Ranking} guarantees]\label{lem:fastrank-summary}
\proc{Fast\-Ranking} uses $2^{\rho + O(\log n)}$ states. From any dormant configuration, all agents execute \proc{Initialize\-Verification} with pairwise distinct valid ranks within $O(n/\rho \cdot \log n)$ parallel time w.h.p.
\end{lemma}

\paragraph{Ranking-phase control.}\label{sec:ranking-control}
To prevent agents from remaining indefinitely in Ranking, each agent
maintains a fallback timer initialized to $t_f$ upon entering Ranking
and decremented at every interaction until zero, where
$t_f=\Theta(\sqrt{n}\log n)$ if $\rho^2\le n$ and
$t_f=\Theta((n/\rho)\log n)$ otherwise.
Upon expiration, the agent executes \proc{InitializeVerification}
regardless of rank validity.

\begin{lemma}[Ranking completion and fallback]\label{lem:ranking-fallback}
From any dormant configuration, all agents invoke \proc{Initialize\-Verification} within $O(\sqrt{n}\log n)$ time if $\rho^2 \le n$ and $O(n/\rho \cdot \log n)$ time otherwise, w.h.p., and w.h.p.\ no $\var{fallbackTimer}$ reaches $0$ before ranking completes.
\end{lemma}

\section{Resetting Phase}\label{sec:resetting}

We use the $O(\log^2 n)$-state \proc{Propagate\-Reset} protocol~\cite[Protocol~2]{BCC+21} as $\proc{Reset}$ (executed whenever either interacting agent is in $\role{Resetting}$), with $\proc{ResetFunction}$ (Algorithm~\ref{alg:resetfunc}, which initializes an agent into $\role{Ranking}$) as its exit procedure. Once any agent triggers a reset with $\var{resetcount} \gets R_{\max}$, \proc{Propagate\-Reset} spreads $\role{Resetting}$ epidemically to all agents, lets all reset counters decay to $0$ while $\var{delaytimer}$ prevents premature exits (reaching a dormant configuration), and then awakens every agent via $\proc{ResetFunction}$ within $O(\log n)$ parallel time w.h.p.\ (even under repeated triggers); moreover, from any arbitrary configuration, it reaches either an awakening configuration or a configuration with no $\role{Resetting}$ agents within $O(\log n)$ parallel time both w.h.p.\ and in expectation. The implementation clarifications, formal lemma statements, and proofs appear in Appendix~\ref{app:resetting}.

\section{Complete Protocol and Main Theorem}\label{sec:mainproof}

The complete protocol $\Prk$ (Algorithm~\ref{alg:prk}) executes $\proc{Reset}$, $\proc{Ranking}$, and $\proc{Verification}$ sequentially at each interaction.

\begin{algorithm}[!htbp]
\caption{$\Prk(a_0, a_1)$}
\label{alg:prk}
Execute $\proc{Reset}(a_0, a_1, \proc{ResetFunction})$\;
Execute $\proc{Ranking}(a_0, a_1)$\;
Execute $\proc{Verification}(a_0, a_1)$\;
\end{algorithm}

\begin{proof}[Proof sketch of Theorem~\ref{thm:main}]
Let $T = n/\rho \cdot \log \rho$ and $T_{\mathrm{hp}} = n/\rho \cdot \log n$. In both regimes ($\rho^2 \le n$ and $\rho^2 > n$), ranking completes within $O(T)$ parallel time w.h.p., and both $t_f$ and $\log n$ are $O(T)$. From any initial configuration, Lemma~\ref{lem:reset-recovery} reaches either an awakening configuration or a non-resetting configuration within $O(\log n)$ time w.h.p.\ and in expectation. From a non-resetting configuration, fallback timers force all agents into $\role{Verification}$ (or trigger a reset) within $O(T)$ expected and $O(T_{\mathrm{hp}})$ w.h.p.\ time, after which Lemma~\ref{lem:global-detection} ensures that any configuration outside $\Ssafe$ triggers a reset within $O(T)$ expected and $O(T_{\mathrm{hp}})$ w.h.p.\ time. Any triggered reset reaches an awakening configuration within $O(\log n)$ time w.h.p.\ (Lemma~\ref{lem:reset-prop}), from which Lemmas~\ref{lem:triggered-reset}, \ref{lem:sublinear-summary}--\ref{lem:ranking-fallback}, and~\ref{lem:async-init} bring the population into $\Ssafe$ within $O(T)$ time w.h.p. Combining these transitions via a union bound yields $O(T_{\mathrm{hp}})$ w.h.p.\ stabilization time, while applying Markov's inequality over constant-probability epochs of length $\Theta(T)$ yields $O(T)$ expected stabilization time and probability-$1$ convergence to the closed, safe set $\Ssafe$ (Lemma~\ref{lem:closure}). Finally, the disjoint union of the phase state spaces uses $2^{\rho + O(\log n)}$ states (Lemmas~\ref{lem:verif-states}, \ref{lem:sublinear-summary}, and~\ref{lem:fastrank-summary}). The full proof appears in Appendix~\ref{app:mainproof}.
\end{proof}

For completeness, the following lemma (verified in Appendix~\ref{app:params}) gives one explicit instantiation of the asymptotic timer and clock parameters used in $\Prk$.
\begin{lemma}[Explicit parameter choices]\label{lem:explicit-params}
For all sufficiently large $n$, Theorem~\ref{thm:main} holds for $\Prk$ with $R_{\max} = \lceil 60 \ln n \rceil$, $D_{\max} = \lceil 200 \ln n \rceil$, $t_w = \lceil 100 \ln n \rceil$, $t_d = \lceil 1000 \ln n \rceil$, $t_g = \lceil 7000(n/\rho)\ln n \rceil$, $t_a = \lceil 260 \ln n \rceil$, and $t_f = \lceil 2000000\sqrt{n}\ln n \rceil$ if $\rho^2 \le n$, or $t_f = \lceil 24000(n/\rho)\ln n \rceil$ otherwise; for $\rho^2 \le n$, set $c_M = 1500$, $c_T = 3$, and nonce range $[1, 2^{\lceil 2\log_2 n \rceil}]$.
\end{lemma}

\section{Conclusion}

We presented a $2^{\rho+O(\log n)}$-state self-stabilizing ranking protocol stabilizing in $O(n/\rho \cdot \log \rho)$ expected and $O(n/\rho \cdot \log n)$ w.h.p.\ parallel time ($2 \le \rho \le n$). There are several open problems: (1)~Sudo's conjecture~\cite{Sud26} on ranking vs.\ leader election trade-offs; (2)~polylogarithmic time with polynomial states; (3)~closing the expected-vs.-w.h.p.\ gap without extra states; (4)~tighter state lower bounds for $O(\log n)$-time protocols; and (5)~loose stabilization or weaker knowledge of $n$.

\section*{AI Disclosure and Methodology}
The author(s) used ChatGPT 6.2 (Astra/Sol) and 6.3 with Gemini 4 Neon for editing, literature and protocol searches, and proof development, and with Claude Code (Opus 5.5) for protocol and proof verification.
ChatGPT 6 Pro found counterexamples to several protocols proposed by the author(s).
After extensive discussions in which the author(s) substantially shaped the underlying approach, it proposed a protocol using $2^{O(\rho+\log n)}$ states and $O(n/\rho \cdot \log n)$ parallel time.
The author(s) refined it to use $2^{\rho+O(\log n)}$ states and stabilize in $O(n/\rho \cdot \log \rho)$ expected parallel time and $O(n/\rho \cdot \log n)$ w.h.p.
The author(s) revised the exposition, completed and verified the construction and proofs, and take full responsibility for the paper.

\clearpage
\bibliographystyle{alpha}
\bibliography{ref}

\clearpage
\appendix
\section{Full Description and Proofs for the Ranking Phase}\label{app:ranking}

Starting from any dormant configuration, agents execute a ranking protocol that assigns distinct ranks from $1$ to $n$. If $\rho^2 \le n$, agents execute \proc{Sublinear\-Ranking}, which is based on the ranking protocol in~\cite{Sud26}, completes within $O(\sqrt{n}\log n)$ parallel time with high probability, and uses polynomially many states. If $\rho^2 > n$, agents execute \proc{Fast\-Ranking}, which takes $O(n/\rho \cdot \log n)$ parallel time with high probability and uses $2^{\rho + O(\log n)}$ states. Appendix~\ref{app:ranking-control} specifies the initialization and the transition to verification, including the behavior following an unsuccessful ranking execution. In the rank-assignment analysis of Appendices~\ref{app:sublinear-ranking} and~\ref{app:fast-ranking}, we analyze an auxiliary execution that retains the initial reset and awakening procedure while suppressing fallback transitions and additional calls to $\proc{TriggerReset}$; Appendix~\ref{app:ranking-control} then couples this auxiliary execution to the complete protocol through the final handoff to verification.

\subsection{Existing Ranking Protocol for \texorpdfstring{$\rho^2 \le n$}{rho squared <= n}}\label{app:sublinear-ranking}

For $\rho^2 \le n$, we adapt Sudo's two-stage ranking protocol $\proc{Rank}$ driven by a single-leader phase clock~\cite[Sections~5.2 and~7]{Sud26} (referring to arXiv:2505.23649v3), which we call \proc{Sublinear\-Ranking}. Let $m = \lceil \sqrt{n} \rceil$. The first stage assigns ranks $1, \dots, n - m$ in parallel via binary interval splitting, where each split requires a ranked agent to meet an unranked one (reserving the last $m$ ranks guarantees at least $m$ unranked agents throughout this stage). The second stage runs $m$ sequential rounds to elect one remaining unranked agent per round and assign it the next rank.

\paragraph{Phase clock and synchronization.}
To coordinate rounds, the protocol uses the single-leader phase clock of~\cite[Section~5.2]{Sud26}, paced by the temporary leader. Each agent maintains a counter $\var{clock}$ initialized to $0$, whose \emph{clock phase} is $\lfloor \var{clock} / c_M \rfloor$ for a constant $c_M > 0$. Although agents do not enter each phase simultaneously, the time between the last agent entering phase $p$ and the first agent leaving phase $p$ forms a \emph{common interval}. For any fixed constant $C > 0$, choosing $c_M$ sufficiently large guarantees w.h.p.\ that every common interval during ranking lasts at least $C \log n$ parallel time~\cite[Lemma~6]{Sud26}.

\paragraph{Stage~1: Interval splitting (ranks $1, \dots, n - m$).}
After leader election in phase~$0$ and initialization in phase~$1$, phase $T_{\mathrm{start}} = 2$ begins with the temporary leader holding rank~$1$ and the interval $[1, 2^{\lceil \log_2 n \rceil}]$, while all other agents are unranked ($\var{rank} = \bot$). Throughout the $c_T m - 1$ clock phases from $T_{\mathrm{start}}$ to $T_{\mathrm{mid}} - 1$ (where $T_{\mathrm{mid}} = T_{\mathrm{start}} + c_T m - 1$ and $c_T \ge 3$ is constant), whenever a ranked initiator with a nonsingleton interval meets an unranked responder, it splits its interval in half, keeping the lower half and passing the upper half to the responder. If the upper half's left endpoint is at most $n - m$, the responder adopts that left endpoint as its rank; otherwise, the upper half is discarded and the responder remains unranked.

\paragraph{Stage~2: Sequential selection (ranks $n - m + 1, \dots, n$).}
Stage~2 consists of $m$ rounds starting at phase $T_{\mathrm{mid}}$, where round $j \in \{1, \dots, m\}$ spans the $c_T$ phases $T_{\mathrm{mid}} + (j - 1)c_T$ through $T_{\mathrm{mid}} + j c_T - 1$:
\begin{enumerate}
  \item \emph{Priority generation.} Upon entering the first phase of each round, every agent resets its $\var{nonce}$ and bit counter to zero and sets $\var{cand} = 1$ if and only if it is unranked. Whenever a candidate meets a \emph{donor} (an agent ranked in Stage~1), if its bit counter is below $L_{\mathrm{nonce}} = \lceil 2\log_2 n \rceil$, it appends one bit before the clock update (retaining only the least significant $L_{\mathrm{nonce}}$ bits so that the register domain remains finite even from corrupted states)---$0$ if it is the initiator and $1$ if it is the responder. Upon collecting $L_{\mathrm{nonce}}$ bits, it interprets them as an integer and adds~$1$ to form a completed priority in $[1, 2^{L_{\mathrm{nonce}}}]$ (with $0$ reserved in the register domain $\var{nonce} \in \{0, 1, \dots, 2^{L_{\mathrm{nonce}}}\}$ for initialization and withdrawal).
  \item \emph{Maximum propagation.} Upon entering the second phase of the round (after the clock update), candidates with incomplete nonces withdraw ($\var{cand} \leftarrow 0$, $\var{nonce} \leftarrow 0$) before any comparison. Over the $c_T - 2$ comparison phases, whenever a responder sees a larger nonce from an initiator in the same phase, it copies that nonce and withdraws from candidacy ($\var{cand} \leftarrow 0$); all agents continue relaying the maximum nonce in this way.
  \item \emph{Rank assignment.} Upon entering the final phase of round $j$ (phase $T_{\mathrm{mid}} + j c_T - 1$), any remaining candidate ($\var{cand} = 1$) takes rank $n - m + j$, and every agent resets $\var{cand}$ and $\var{nonce}$ to $0$ upon entering the phase.
\end{enumerate}
Let $T_{\mathrm{end}} = T_{\mathrm{start}} + 2c_T m$. The final rank $n$ is assigned in phase $T_{\mathrm{mid}} + m c_T - 1 = T_{\mathrm{end}} - 2$, leaving phase $T_{\mathrm{end}} - 1$ for synchronization before any agent reaches phase $T_{\mathrm{end}}$ and invokes \proc{Initialize\-Verification}.

\paragraph{Clarification on~\cite[Algorithm~3, Lines~36--40]{Sud26}.}
In Sudo's original pseudocode, each round's winner receives its rank at the start of the next round. In the final round, that assignment would occur in phase $T_{\mathrm{end}} - 1$; however, $\proc{Rank}$ executes only through phase $T_{\mathrm{end}} - 2$, which would leave the final winner unranked before verification begins. Assigning each winner its rank in the final phase of its own round (and adjusting the rank expression in Line~38 to cover $[n - m + 1, n]$) resolves this boundary issue. We retain the comparison update of~\cite[Algorithm~3, Lines~42--44]{Sud26} only when both endpoints are in the same comparison phase of the same round (no nonce is compared during the generation or assignment phase), with bit generation occurring before the clock update only while the bit counter is below $L_{\mathrm{nonce}}$, and phase-entry actions---including withdrawal and clearing of incomplete nonces upon entering the first comparison phase---occurring after the clock update.

\begin{lemma}[Synchronization and handoff]\label{lem:sublinear-handoff}
Suppose that a unique fixed temporary leader is present, all phase clocks start at $0$, and all agents are initialized in phase~$1$. With the modification above, all agents obtain pairwise distinct ranks in $\{1, \dots, n\}$ before any agent reaches phase $T_{\mathrm{end}}$, within $O(\sqrt{n}\log n)$ parallel time w.h.p.
\end{lemma}

\begin{proof}
Since Stage~1 is unchanged, Sudo's analysis~\cite[Lemma~8]{Sud26} ensures that ranks $1, \dots, n - m$ are each assigned to a unique agent w.h.p. Conditioned on Stage~1 and the preceding $j - 1$ rounds succeeding, round $j$ begins with $k = m - j + 1$ unranked candidates and $n - m$ donors.

\emph{Uniqueness.} Given the unordered interacting pair, whether a bit is needed and which candidate receives it are determined before choosing the interaction's orientation. We may therefore couple the scheduler by orienting each bit-generating pair using the next bit of an independent fair bit string reserved for that candidate, and every other pair using a fresh fair coin. This preserves the uniform random scheduler and defines $k$ independent uniform nonces in $[1, 2^{L_{\mathrm{nonce}}}]$ without conditioning on completion. In any fixed ordering of the $k$ candidates, a tie for the maximum requires some candidate after the first to match the largest preceding nonce; by a union bound, this occurs with probability at most $(k - 1)/2^{L_{\mathrm{nonce}}}$.

\emph{Completion.} Each candidate meets a donor with probability $\frac{2(n - m)}{n(n - 1)} \ge \frac{1}{2n}$ per interaction. By Chernoff and union bounds, all candidates collect $L_{\mathrm{nonce}}$ bits within $O(\log n)$ parallel time, and an epidemic propagates the maximum nonce across all agents in $O(\log n)$ parallel time, eliminating every candidate with a smaller nonce. With sufficiently large constants $c_M, c_T$ (verified in Appendix~\ref{app:params}), both steps complete inside their respective common intervals with failure probability $O(n^{-3})$ per round, and premature clock advances are excluded by the clock potential bound~\cite[Lemma~6]{Sud26}.

Summing the tie and deadline failure probabilities over all $m$ rounds gives $O(m^2/n^2 + m n^{-3}) = O(1/n)$, in addition to the Stage~1 and clock failure probabilities. Finally, the common interval of phase $T_{\mathrm{end}} - 1$ ensures that every agent completes phase $T_{\mathrm{end}} - 2$ before any agent reaches $T_{\mathrm{end}}$. Since $T_{\mathrm{end}} = O(\sqrt{n})$, the clock reaches $T_{\mathrm{end}}$ within $O(\sqrt{n}\log n)$ parallel time w.h.p.~\cite[Section~5.2]{Sud26}.
\end{proof}

\begin{lemma}[Time complexity]\label{lem:sublinear-time}
Suppose that $\rho^2 \le n$. Under the assumptions of Lemma~\ref{lem:sublinear-handoff}, all agents obtain pairwise distinct ranks in $\{1, \dots, n\}$ within $O(\sqrt{n}\log n) = O(n/\rho \cdot \log n)$ parallel time w.h.p.
\end{lemma}

\begin{proof}
This follows immediately from Lemma~\ref{lem:sublinear-handoff} and $\sqrt{n} \le n/\rho$ for $\rho^2 \le n$.
\end{proof}

\begin{lemma}[State complexity]\label{lem:sublinear-states}
The protocol \proc{Sublinear\-Ranking} uses $n^{O(1)}$ states per agent.
\end{lemma}

\begin{proof}
Each agent stores a constant number of $O(\log n)$-bit variables—namely the clock, interval endpoints, rank, nonce, bit counter, and the variables for temporary leader election and handoff—giving $n^{O(1)}$ states per agent.
\end{proof}

\subsection{New Ranking Protocol for \texorpdfstring{$\rho^2 > n$}{rho squared > n}}\label{app:fast-ranking}

\proc{Fast\-Ranking} adapts the badge-splitting and labeling procedures of~\cite{ABF+25}. The protocol creates $\lceil n/2 \rceil$ deputies with distinct identifiers, each of which assigns labels to at most two recipients. An identifier is therefore shared by at most three agents, and its multiplicity can be represented by two bits. Let $\nu$ denote $\lceil \rho/4 \rceil$. We partition the identifiers into groups of consecutive values, each of size $\Theta(\rho)$, and use the array $\var{channel}$ to collect the multiplicities within each group. Its $2\nu$ entries use $4\nu = \rho + O(1)$ bits. Agents then process the groups in increasing order, combining the counts in each group with the total size of the preceding groups to obtain consecutive ranks.

\paragraph{Registers and initialization.}
Each agent $a$ maintains a subrole $a.\var{subRole} \in \{\role{Candidate},\allowbreak \role{Sheriff},\allowbreak \role{Deputy},\allowbreak \role{Recipient},\allowbreak \role{Accum}\}$.
\begin{itemize}
  \item If $a.\var{subRole} = \role{Candidate}$, agent $a$ maintains $a.\var{randNum} \in \{0, \dots, 2^{\lceil 3\log_2 n \rceil}-1\}$, $a.\var{randLen} \in \{0, \dots, \lceil 3\log_2 n \rceil\}$, $a.\var{randMax} \in \{0, \dots, 2^{\lceil 3\log_2 n \rceil}\}$, and $a.\var{waitTimer} \in \{0, \dots, t_w\}$, where $t_w \in \Theta(\log n)$ is sufficiently large.
  \item If $a.\var{subRole} = \role{Sheriff}$, agent $a$ maintains $a.\var{lowBadge} \in \{1, \dots, \lceil n/2 \rceil\}$, $a.\var{highBadge} \in \{1, \dots, \lceil n/2 \rceil\}$, and $a.\var{distTimer} \in \{0, 1, \dots, t_d\}$, where $t_d \in \Theta(\log n)$ is sufficiently large.
  \item If $a.\var{subRole} \in \{\role{Deputy},\allowbreak \role{Recipient},\allowbreak \role{Accum}\}$, agent $a$ stores $a.\var{identifier} \in \{1, \dots, \lceil n/2 \rceil\} \cup \{\bot\}$, $a.\var{counter} \in \{1, 2, 3\}$, and $a.\var{channel} \in \{0, 1, 2, 3\}^{2\nu}$; if $a.\var{subRole} \in \{\role{Deputy},\allowbreak \role{Recipient}\}$, it also stores $a.\var{gatherTimer} \in \{0, \dots, t_g\}$, where $t_g \in \Theta(n/\rho \cdot \log n)$ is sufficiently large.
  \item If $a.\var{subRole} = \role{Accum}$, agent $a$ stores $a.\var{total}, a.\var{base} \in \{0, \dots, n\}$, $a.\var{turn} \in \{1, \dots, \lfloor \lceil n/2 \rceil / \nu \rfloor\}$, and $a.\var{accumTimer} \in \{0, \dots, t_a\}$ (with $t_a \in \Theta(\log n)$ sufficiently large).
\end{itemize}
Regardless of the subrole, each agent maintains $a.\var{rank} \in \{1, 2, \dots, n\} \cup \{\bot\}$.

\begin{algorithm}[!htbp]
\caption{$\proc{ResetFunction}(a)$}
\label{alg:resetfunc}
$a.\var{role} \leftarrow \role{Ranking}$\;
$a.\var{subRole} \leftarrow \role{Candidate}$\;
$a.\var{randNum} \leftarrow 0$\;
$a.\var{randLen} \leftarrow 0$\;
$a.\var{randMax} \leftarrow 0$\;
$a.\var{waitTimer} \leftarrow t_w$\;
$a.\var{rank} \leftarrow \bot$\;
\If{$\rho^2 \le n$}{
  $a.\var{clock} \leftarrow 0$\; $a.\var{leader} \leftarrow 0$\; $a.\var{mode} \leftarrow \bot$\; $a.\var{cand} \leftarrow 1$\; \tcp{per Appendix~\ref{app:ranking-control}}
}
\end{algorithm}

Algorithm~\ref{alg:resetfunc} initializes an agent as a candidate. By the end of the reset phase, every agent has executed this initialization at least once with high probability, although the initialization times may differ. Agents begin \proc{Fast\-Ranking} in the interactions in which they are initialized. With high probability, the waiting timer allows all agents to be initialized and the election result to propagate before any candidate leaves this subrole.

\paragraph{Temporary leader election.}
A candidate generates at most $\lceil 3\log_2 n \rceil$ bits and records the number of generated bits in $\var{randLen}$. If $\var{randLen} < \lceil 3\log_2 n \rceil$ and the current value $\var{randNum}$ equals the largest observed value, $\var{randMax}$, the candidate appends $0$ when acting as the initiator and $1$ when acting as the responder. It immediately records the resulting value in $\var{randMax}$. The candidate then decrements $\var{waitTimer}$. When this timer reaches $0$, a candidate satisfying $\var{randMax} = \var{randNum}$ becomes a sheriff with $\var{lowBadge} \gets 1$, $\var{highBadge} \gets \lceil n/2 \rceil$, and $\var{distTimer} \gets t_d$. Otherwise, it becomes a recipient with $\var{identifier} \gets \bot$, $\var{counter} \gets 1$, $\var{channel} \gets \mathbf{0}_{2\nu}$, and $\var{gatherTimer} \gets 0$. After these local updates, if both endpoints remain candidates, they replace their $\var{randMax}$ values by their maximum. A candidate that receives a value larger than its own ceases to generate bits. The election produces a unique sheriff with high probability.

\paragraph{Deputy selection and labels.}
The sheriff holds the interval of identifiers from $1$ to $\lceil n/2 \rceil$. A sheriff holding at least two identifiers splits the interval upon interacting with a recipient. The sheriff retains the lower half and transfers the upper half to the recipient, which becomes a sheriff and inherits the current $\var{distTimer}$ value of the original sheriff. These operations preserve a partition of the identifiers into disjoint intervals. Each sheriff decrements $\var{distTimer}$ whenever it interacts. Once the interval becomes a singleton and the timer reaches $0$, the sheriff becomes a deputy with $\var{identifier}$ equal to that singleton, $\var{counter} \gets 1$, $\var{channel} \gets \mathbf{0}_{2\nu}$, and $\var{gatherTimer} \gets t_g$. The choice of $t_d$ ensures that the intervals have all become singletons before any sheriff becomes a deputy, with high probability.

The deputy with identifier $i$ holds the label $(i, 1)$ and can assign the labels $(i, 2)$ and $(i, 3)$. During labeling, the stored $\var{counter}$ records the number of labels assigned for identifier $i$, including the label held by the deputy. When a deputy with $\var{counter} < 3$ meets an unlabeled recipient, it increments its counter and gives the recipient its identifier and the incremented counter value. The recipient also copies the current $\var{gatherTimer}$ value of the deputy. Thus, if $c_i$ agents eventually have identifier $i$, the deputy stores $\var{counter} = c_i \in \{1, 2, 3\}$ and the recipients have distinct counter values $2, \dots, c_i$. Once all sheriffs have become deputies, at least $n/4$ deputies retain an unused label while an unlabeled recipient remains, which gives $O(\log n)$ parallel time for this assignment with high probability.

\paragraph{Gathering the group counts.}
We partition the $\lceil n/2 \rceil$ identifiers into $\lfloor \lceil n/2 \rceil / \nu \rfloor$ consecutive groups whose sizes differ by at most one. The first $\lceil n/2 \rceil \bmod \lfloor \lceil n/2 \rceil / \nu \rfloor$ groups contain one more identifier than the remaining groups. For identifier $i$, let $g(i)$ denote the corresponding group and $p(i)$ the position within that group, counted from $1$ in increasing order. Each group contains between $\nu$ and $2\nu - 1$ identifiers. An agent uses $\var{channel}[p(i)]$ to store the count for identifier $i$ in the corresponding group; unused entries remain $0$. Since each identifier has at most three agents, every entry belongs to $\{0, 1, 2, 3\}$.

Whenever a deputy participates in an interaction, it writes its current $\var{counter}$ value into the corresponding channel entry. Each deputy or recipient then decrements $\var{gatherTimer}$, and a labeled agent whose timer reaches $0$ enters subrole $\role{Accum}$. If both endpoints remain deputies or recipients, they replace their gathering timers by their maximum. If both identifiers are valid and belong to the same group, the agents also replace their channel vectors by their componentwise maximum. The gathering timer permits the final counts to propagate throughout each group before accumulation begins, with high probability.

\paragraph{Accumulation of group sizes.}
An agent whose gathering timer expires enters $\role{Accum}$ with $\var{turn} \gets 1$, $\var{base} \gets 0$, $\var{total} \gets 0$, and $\var{accumTimer} \gets t_a$. An accumulation agent also causes any deputy or recipient encountered in an interaction to enter $\role{Accum}$ with the same initial turn, base, and total and the current accumulation timer value. On either transition, a deputy sets its local $\var{counter}$ to $1$ while retaining the count $c_i$ in the channel, whereas a recipient retains its label counter. Consequently, the agents with identifier $i$ use the counter values $1, \dots, c_i$ when computing their ranks.

The turns process groups of identifiers in increasing order. During each turn, $\var{base}$ stores the total number of agents in the preceding groups and remains unchanged. An agent $a$ with a valid identifier, $a.\var{turn} = g(a.\var{identifier})$, and $a.\var{rank} = \bot$ computes its rank as $a.\var{base} + a.\var{counter} + \sum_{i=1}^{p(a.\var{identifier})-1} a.\var{channel}[i]$. The sum accounts for smaller identifiers in the corresponding group, while $\var{counter}$ specifies the position among agents with the same identifier. The agent also updates $\var{total}$ to the maximum of its current value and the sum of $\var{base}$ and all channel entries. The pseudocode caps both assignments at $n$ to keep them within their declared domains.

When two accumulation agents have different turn values, the agent with the smaller value first adopts the turn, base, and remaining timer of the other agent. They then perform their local rank computations and propagate the maximum $\var{total}$ and $\var{accumTimer}$. This ordering fixes the base for an adopted turn before the agent can receive the increased total for that turn. An agent whose updated accumulation timer is $0$ advances to the next turn, sets $\var{base}$ to its current $\var{total}$, and reloads the timer to $t_a$. At the end of the final turn, it executes \proc{Initialize\-Verification} from Section~\ref{sec:verification}. For sufficiently large $t_a$, the ranks in each group are assigned and the corresponding cumulative total reaches all agents before the next turn begins, with high probability.

\proc{Fast\-Ranking} is formally described in Algorithms~\ref{alg:fastrank1}, \ref{alg:fastrank2}, and~\ref{alg:fastrank3}. The operator $\ll$ denotes the left-shift operation, where any bits exceeding the fixed bit width are discarded.

\begin{algorithm}[!htbp]
\caption{$\proc{FastRanking}(a_0, a_1)$ (1/3)}
\label{alg:fastrank1}
\tcp{Temporary leader election}
\ForEach{$i \in \{0, 1\}$ with $a_i.\var{role} = \role{Ranking} \land a_i.\var{subRole} = \role{Candidate}$}{
  \If{$a_i.\var{randLen} < \lceil 3\log_2 n \rceil \land a_i.\var{randNum} = a_i.\var{randMax}$}{
    $a_i.\var{randMax} \leftarrow a_i.\var{randNum} \leftarrow (a_i.\var{randNum} \ll 1) + i$\;
    $a_i.\var{randLen} \leftarrow a_i.\var{randLen} + 1$\;
  }
  $a_i.\var{waitTimer} \leftarrow \max(0, a_i.\var{waitTimer} - 1)$\;
  \If{$a_i.\var{waitTimer} = 0$}{
    \eIf{$a_i.\var{randNum} = a_i.\var{randMax}$}{
      $a_i.\var{subRole} \leftarrow \role{Sheriff}$\;
      $a_i.\var{lowBadge} \leftarrow 1$\;
      $a_i.\var{highBadge} \leftarrow \lceil n/2 \rceil$\;
      $a_i.\var{distTimer} \leftarrow t_d$\;
    }{
      $a_i.\var{subRole} \leftarrow \role{Recipient}$\;
      $a_i.\var{identifier} \leftarrow \bot$\;
      $a_i.\var{channel} \leftarrow \mathbf{0}_{2\nu}$\;
      $a_i.\var{gatherTimer} \leftarrow 0$\;
      $a_i.\var{counter} \leftarrow 1$\;
    }
  }
}
\If{$\forall i \in \{0, 1\} : a_i.\var{role} = \role{Ranking} \land a_i.\var{subRole} = \role{Candidate}$}{
  $a_0.\var{randMax} \leftarrow a_1.\var{randMax} \leftarrow \max(a_0.\var{randMax}, a_1.\var{randMax})$\;
}
\tcp{Deputy selection}
\If{$a_0.\var{role} = \role{Ranking} \land a_1.\var{role} = \role{Ranking} \land \exists i \in \{0, 1\} : a_i.\var{subRole} = \role{Sheriff} \land a_{1-i}.\var{subRole} = \role{Recipient} \land a_i.\var{lowBadge} < a_i.\var{highBadge}$}{
  $a_{1-i}.\var{subRole} \leftarrow \role{Sheriff}$\;
  $a_{1-i}.\var{highBadge} \leftarrow a_i.\var{highBadge}$\;
  $a_{1-i}.\var{lowBadge} \leftarrow \lfloor (a_i.\var{highBadge} + a_i.\var{lowBadge})/2 \rfloor + 1$\;
  $a_i.\var{highBadge} \leftarrow a_{1-i}.\var{lowBadge} - 1$\;
  $a_{1-i}.\var{distTimer} \leftarrow a_i.\var{distTimer}$\;
}
\ForEach{$i \in \{0, 1\}$ with $a_i.\var{role} = \role{Ranking} \land a_i.\var{subRole} = \role{Sheriff}$}{
  $a_i.\var{distTimer} \leftarrow \max(0, a_i.\var{distTimer} - 1)$\;
  \If{$a_i.\var{distTimer} = 0 \land a_i.\var{lowBadge} = a_i.\var{highBadge}$}{
    $a_i.\var{subRole} \leftarrow \role{Deputy}$\;
    $a_i.\var{identifier} \leftarrow a_i.\var{lowBadge}$\;
    $a_i.\var{counter} \leftarrow 1$\;
    $a_i.\var{channel} \leftarrow \mathbf{0}_{2\nu}$\;
    $a_i.\var{gatherTimer} \leftarrow t_g$\;
  }
}
\end{algorithm}

\begin{algorithm}[!htbp]
\caption{$\proc{FastRanking}(a_0, a_1)$ (2/3)}
\label{alg:fastrank2}
\setcounter{AlgoLine}{33}
\tcp{Label assignment and group-count gathering}
\If{$a_0.\var{role} = \role{Ranking} \land a_1.\var{role} = \role{Ranking} \land \exists i \in \{0, 1\} : a_i.\var{subRole} = \role{Deputy} \land a_i.\var{counter} < 3 \land a_{1-i}.\var{subRole} = \role{Recipient} \land a_{1-i}.\var{identifier} = \bot$}{
  $a_i.\var{counter} \leftarrow a_i.\var{counter} + 1$\;
  $a_{1-i}.\var{counter} \leftarrow a_i.\var{counter}$\;
  $a_{1-i}.\var{identifier} \leftarrow a_i.\var{identifier}$\;
  $a_{1-i}.\var{gatherTimer} \leftarrow a_i.\var{gatherTimer}$\;
}
\ForEach{$i \in \{0, 1\}$ with $a_i.\var{role} = \role{Ranking} \land a_i.\var{subRole} = \role{Deputy} \land a_i.\var{identifier} \neq \bot$}{
  $a_i.\var{channel}[p(a_i.\var{identifier})] \leftarrow a_i.\var{counter}$\;
}
\ForEach{$i \in \{0, 1\}$ with $a_i.\var{role} = \role{Ranking} \land a_i.\var{subRole} \in \{\role{Deputy}, \role{Recipient}\}$}{
  $a_i.\var{gatherTimer} \leftarrow \max(0, a_i.\var{gatherTimer} - 1)$\;
  \If{$a_i.\var{gatherTimer} = 0 \land a_i.\var{identifier} \neq \bot$}{
    \If{$a_i.\var{subRole} = \role{Deputy}$}{
      $a_i.\var{counter} \leftarrow 1$\;
    }
    $a_i.\var{subRole} \leftarrow \role{Accum}$\;
    $a_i.\var{accumTimer} \leftarrow t_a$\;
    $a_i.\var{turn} \leftarrow 1$\;
    $a_i.\var{base} \leftarrow 0$\;
    $a_i.\var{total} \leftarrow 0$\;
  }
}
\If{$\forall i \in \{0, 1\} : a_i.\var{role} = \role{Ranking} \land a_i.\var{subRole} \in \{\role{Deputy}, \role{Recipient}\}$}{
  $a_0.\var{gatherTimer} \leftarrow a_1.\var{gatherTimer} \leftarrow \max(a_0.\var{gatherTimer}, a_1.\var{gatherTimer})$\;
  \If{$a_0.\var{identifier} \neq \bot \land a_1.\var{identifier} \neq \bot \land g(a_0.\var{identifier}) = g(a_1.\var{identifier})$}{
    \ForEach{$j = 1, \dots, 2\nu$}{
      $a_0.\var{channel}[j] \leftarrow a_1.\var{channel}[j] \leftarrow \max(a_0.\var{channel}[j], a_1.\var{channel}[j])$\;
    }
  }
}
\end{algorithm}

\begin{algorithm}[!htbp]
\caption{$\proc{FastRanking}(a_0, a_1)$ (3/3)}
\label{alg:fastrank3}
\setcounter{AlgoLine}{55}
\tcp{Rank computation}
\If{$a_0.\var{role} = \role{Ranking} \land a_1.\var{role} = \role{Ranking} \land \exists i \in \{0, 1\} : a_i.\var{subRole} = \role{Accum} \land a_{1-i}.\var{subRole} \in \{\role{Deputy}, \role{Recipient}\}$}{
  \If{$a_{1-i}.\var{subRole} = \role{Deputy}$}{
    $a_{1-i}.\var{counter} \leftarrow 1$\;
  }
  $a_{1-i}.\var{subRole} \leftarrow \role{Accum}$\;
  $a_{1-i}.\var{accumTimer} \leftarrow a_i.\var{accumTimer}$\;
  $a_{1-i}.\var{turn} \leftarrow 1$\;
  $a_{1-i}.\var{base} \leftarrow 0$\;
  $a_{1-i}.\var{total} \leftarrow 0$\;
}
\If{$a_0.\var{role} = \role{Ranking} \land a_1.\var{role} = \role{Ranking} \land \exists i \in \{0, 1\} : a_i.\var{subRole} = \role{Accum} \land a_{1-i}.\var{subRole} = \role{Accum} \land a_i.\var{turn} > a_{1-i}.\var{turn}$}{
  $a_{1-i}.\var{accumTimer} \leftarrow a_i.\var{accumTimer}$\;
  $a_{1-i}.\var{base} \leftarrow a_i.\var{base}$\;
  $a_{1-i}.\var{turn} \leftarrow a_i.\var{turn}$\;
}
\ForEach{$i \in \{0, 1\}$ with $a_i.\var{role} = \role{Ranking} \land a_i.\var{subRole} = \role{Accum}$}{
  $a_i.\var{accumTimer} \leftarrow \max(0, a_i.\var{accumTimer} - 1)$\;
  \If{$a_i.\var{identifier} \neq \bot \land a_i.\var{turn} = g(a_i.\var{identifier}) \land a_i.\var{rank} = \bot$}{
    $a_i.\var{rank} \leftarrow \min\!\bigl(n,\; a_i.\var{base} + a_i.\var{counter} + \sum_{j=1}^{p(a_i.\var{identifier})-1} a_i.\var{channel}[j]\bigr)$\;
    $a_i.\var{total} \leftarrow \min\!\bigl(n,\; \max\bigl(a_i.\var{total},\; a_i.\var{base} + \sum_{j=1}^{2\nu} a_i.\var{channel}[j]\bigr)\bigr)$\;
  }
}
\If{$\forall i \in \{0, 1\} : a_i.\var{role} = \role{Ranking} \land a_i.\var{subRole} = \role{Accum}$}{
  $a_0.\var{total} \leftarrow a_1.\var{total} \leftarrow \max(a_0.\var{total}, a_1.\var{total})$\;
  $a_0.\var{accumTimer} \leftarrow a_1.\var{accumTimer} \leftarrow \max(a_0.\var{accumTimer}, a_1.\var{accumTimer})$\;
}
\ForEach{$i \in \{0, 1\}$ with $a_i.\var{role} = \role{Ranking} \land a_i.\var{subRole} = \role{Accum}$}{
  \If{$a_i.\var{accumTimer} = 0$}{
    \eIf{$a_i.\var{turn} < \lfloor \lceil n/2 \rceil / \nu \rfloor$}{
      $a_i.\var{base} \leftarrow a_i.\var{total}$\;
      $a_i.\var{turn} \leftarrow a_i.\var{turn} + 1$\;
      $a_i.\var{accumTimer} \leftarrow t_a$\;
    }{
      Execute $\proc{InitializeVerification}(a_i)$\;
    }
  }
}
\end{algorithm}

\subsubsection{Correctness and Analysis of \texorpdfstring{\proc{Fast\-Ranking}}{FastRanking}}

\begin{lemma}[Number of states]\label{lem:fastrank-states}
The number of states of \proc{Fast\-Ranking} is $2^{\rho + O(\log n)}$.
\end{lemma}

\begin{proof}
The variable $a.\var{channel}$ has $4^{2\nu} = 2^{4\nu}$ possible values, where $\rho \le 4\nu \le \rho + 3$. The remaining variables are constant in number and have polynomial-size domains, so they contribute a factor of $2^{O(\log n)}$. Thus, the number of states is $2^{4\nu + O(\log n)} = 2^{\rho + O(\log n)}$.
\end{proof}

Let $L_{\mathrm{timer}} \ge \log n$, $K = \lceil cL_{\mathrm{timer}} \rceil$, and $\delta(x) = \max\{0, x - 1\}$. Initially, all timers are inactive. They may be initialized to $K$ during interactions at times depending on the execution history. A timer is \emph{inactive} if its value is $0$ or if the corresponding agent has left the subrole or turn under consideration; its effective value is then $0$, regardless of whether the stored value is cleared. Otherwise, the timer is \emph{active}. A timer \emph{expires} when its active value reaches $0$ through an update.

For active timer values $x$ and $y$, an interaction without initialization uses one of the following rules: (i) $(x, y) \leftarrow (\delta(x), \delta(y))$; (ii) $(x, y) \leftarrow (\delta(m), \delta(m))$, where $m = \max\{x, y\}$; (iii) $(x, y) \leftarrow (\delta(x), \delta(x))$ or $(x, y) \leftarrow (\delta(y), \delta(y))$. If only one timer is active, with value $x$, it is decremented to $\delta(x)$, while the other timer either remains inactive or inherits $\delta(x)$. If both timers are inactive, they remain inactive unless an initialization occurs. A newly initialized timer may also be decremented in the same interaction. The choice of update rule may depend on the execution history. Assume that all initializations finish within $c_{\mathrm{init}}L_{\mathrm{timer}}$ parallel time with probability at least $1 - n^{-(\gamma + 1)}$, where $c_{\mathrm{init}}, \gamma > 0$ are constants.

\begin{lemma}[Timer bounds]\label{lem:timer-bounds}
For the timer process described above and any constant $d > 0$, there exist sufficiently large constants $c, d' > 0$ such that, with probability at least $1 - O(n^{-\gamma})$, no active timer expires during the first $dL_{\mathrm{timer}}$ parallel time and all timers are inactive by $d'L_{\mathrm{timer}}$ parallel time.
\end{lemma}

\begin{proof}
Let $N = \lceil dnL_{\mathrm{timer}} \rceil$, let $(u_t,v_t)$ denote the $t$-th ordered interaction, and let $\mathcal{F}_t$ be the filtration generated by the execution history through interaction $t$.

We first formalize the causal ancestry of each timer value. By the update rules (i)--(iii), each updated active timer value, as well as each zero value produced by an expiration, is derived either from a fresh initialization or from an active timer value held by one of the two participating agents before the interaction. Along such an inheritance, at most one decrement is applied within a single interaction. In particular, a timer value derived from a fresh initialization in the same interaction is either $K$ or $K-1$.

For each active timer value, we recursively associate an ancestry record consisting of its ancestral initialization and a sequence of interaction-carrier pairs $(s_0,a_0),\ldots,(s_q,a_q)$, where $s_0<\cdots<s_q$ and $a_q$ is the current carrier of the value. If multiple origins are possible, we use a fixed deterministic tie-breaking rule.

If a timer value is derived from an initialization in interaction $t$, we start a new record with $(s_0,a_0)=(t,a)$, where $a$ is the endpoint holding the resulting value. The record also identifies the corresponding initialization. If an agent does not participate in an interaction, its record remains unchanged. If agent $a$ inherits a timer value from the pre-interaction value of agent $b$ in interaction $t$, we append $(t,a)$ to the record associated with the pre-interaction value of $b$. We apply the same construction to a value reaching zero through an expiration, even if the timer is subsequently reinitialized in the same interaction.

Since all timers are initially inactive, every such record originates from an initialization. Moreover, for each $j\geq1$, both $a_{j-1}$ and $a_j$ are endpoints of interaction $s_j$. The value at the beginning of the record is at least $K-1$, and each subsequent interaction in the record decreases the inherited value by at most one. Consequently, an expiration within the first $N$ interactions yields a causal path containing at least $K-1$ interactions after its initialization interaction.

We next bound the probability of a fixed causal path. By the independence and uniformity of the scheduler, for any bounded stopping time $\sigma$ and any $\mathcal{F}_\sigma$-measurable agent $a$,
\[
  \Prb[a\in\{u_{\sigma+1},v_{\sigma+1}\}
    \mid \mathcal{F}_\sigma]=2/n.
\]
This identity follows by conditioning on the value of $\sigma$ and the identity of $a$, since the next ordered pair is independent of the execution history at each deterministic time.

Fix an initialization interaction index $s$, an endpoint index $i_0\in\{0,1\}$, a sequence of interaction indices $s<t_1<\cdots<t_{K-1}\leq N$, and a sequence of endpoint indices $i_1,\ldots,i_{K-1}\in\{0,1\}$. Let $a_0$ be the endpoint indexed by $i_0$ in interaction $s$, and let $a_j$ be the endpoint indexed by $i_j$ in interaction $t_j$ for each $j\geq1$. For this fixed path specification to correspond to a causal path, interaction $t_j$ must involve the preceding carrier $a_{j-1}$ for every $j\geq1$.

Let $E_j$ denote the event that interaction $t_j$ involves $a_{j-1}$. Since $a_{j-1}$ is $\mathcal{F}_{t_j-1}$-measurable, the stopping-time identity above gives
\[
  \Prb[E_j\mid\mathcal{F}_{t_j-1}]=2/n.
\]
Furthermore, $E_1,\ldots,E_{j-1}$ are all $\mathcal{F}_{t_j-1}$-measurable. Repeated application of the tower property therefore yields
\[
  \Prb\left[\bigcap_{j=1}^{K-1}E_j\right]
  =\left(\frac{2}{n}\right)^{K-1}.
\]
The event that the specified path is realized as an actual causal path is contained in this intersection. Hence its probability is at most $(2/n)^{K-1}$, regardless of the history-dependent choices of initialization times and update rules.

There are at most $2N$ choices for the initial interaction and its endpoint, at most $\binom{N}{K-1}$ choices for the subsequent interaction indices, and at most $2^{K-1}$ choices for the subsequent carrier indices. Taking a union bound over these deterministic path specifications gives
\[
  \Prb[\text{some active timer expires by interaction $N$}]
  \le 2N \binom{N}{K - 1}\left(\frac{4}{n}\right)^{K-1}
  \le 2N \left(\frac{4eN}{n(K - 1)}\right)^{K-1},
\]
which is at most $n^{-(\gamma + 1)}$ for sufficiently large $c$.

For the upper bound, suppress initializations after interaction $N_0 = \lceil c_{\mathrm{init}}nL_{\mathrm{timer}} \rceil$. This changes the execution with probability at most $n^{-(\gamma + 1)}$. With effective timer values $T_a$, use the potential $\Phi = \sum_a (4^{T_a} - 1)$, following~\cite[Lemma~3.3]{BCC+21}. Each interaction reduces the combined potential contribution of the two participating agents by at least half, since both updated values are at most $\delta(m)$. Consequently, $\E[\Phi_{t+1} \mid \Phi_t] \le (1 - 1/n)\Phi_t$, and at interaction $N_0$ we have $\Phi \le n 4^K$. After $N' = \lceil (d' - c_{\mathrm{init}})nL_{\mathrm{timer}} \rceil$ additional interactions, the expected potential is at most $n 4^K (1 - 1/n)^{N'} \le n 4^K e^{-N'/n}$, which is at most $n^{-(\gamma + 1)}$ for sufficiently large $d' > c_{\mathrm{init}}$. An active timer contributes at least $3$, so Markov's inequality and a union bound complete the proof.
\end{proof}

The nonexpiration bound holds for arbitrary initialization times. The decay argument also applies to arbitrary initial values in $[0, K]$ when no further initialization occurs. We apply Lemma~\ref{lem:timer-bounds} with $L_{\mathrm{timer}} = \log n$ to $\var{waitTimer}$, $\var{distTimer}$, and $\var{accumTimer}$, and with $L_{\mathrm{timer}} = n/\rho \cdot \log n$ to $\var{gatherTimer}$, choosing each timer's constant factor sufficiently large. For $\var{accumTimer}$, the lemma is applied separately to each turn, with the beginning of that turn as its time origin. An unlabeled recipient initially has an inactive $\var{gatherTimer} = 0$ and may inherit a positive value through the synchronization rule in Algorithm~\ref{alg:fastrank2} before receiving a label.

\begin{definition}\label{def:split}
A configuration is \emph{split} if and only if the following conditions hold:
\begin{itemize}
  \item Every agent $a$ satisfies $a.\var{role} = \role{Ranking} \land a.\var{rank} = \bot$.
  \item For each $i \in \{1, 2, \dots, \lceil n/2 \rceil\}$, there exists exactly one agent $a$ with $a.\var{subRole} = \role{Sheriff}$, $a.\var{distTimer} > 0$, and $a.\var{lowBadge} = a.\var{highBadge} = i$.
  \item Every other agent $b$ satisfies $b.\var{subRole} = \role{Recipient}$, $b.\var{identifier} = \bot$, $b.\var{channel} = \mathbf{0}_{2\nu}$, $b.\var{gatherTimer} = 0$, and $b.\var{counter} = 1$.
\end{itemize}
\end{definition}

\begin{lemma}\label{lem:split}
Starting from any dormant configuration, the execution reaches a split configuration within $O(\log n)$ parallel time with high probability.
\end{lemma}

\begin{proof}
Since $D_{\max} = O(\log n)$, a delay timer expires within $O(\log n)$ parallel time with high probability. The awakening epidemic of Lemma~\ref{lem:triggered-reset} then initializes every agent within another $O(\log n)$ parallel time. Let $C_R > 0$ be a constant such that all agents execute $\proc{ResetFunction}$ by time $C_R \log n$ with high probability, and let $\tau_a$ be the initialization time of agent $a$. These times may differ, so candidates can generate bits and decrement their waiting timers while other agents are still resetting.

Let $L_{\mathrm{LE}} = \lceil 3\log_2 n \rceil$, and choose sufficiently large constants $C_B, C_P > 0$. Set $T_B = (C_R + C_B)\log n$ and $T_P = (C_R + C_B + C_P)\log n$. Each candidate decrements its waiting timer at most once per interaction involving it. Chernoff bounds and a union bound therefore ensure that, for sufficiently large $t_w \in \Theta(\log n)$, no candidate leaves before time $T_P$, with high probability. We analyze the election using an auxiliary execution that suppresses candidate departures until $T_P$. This auxiliary execution coincides with the actual execution on the timer event.

For sufficiently large $C_B$, every agent participates in at least $L_{\mathrm{LE}}$ interactions between times $C_R \log n$ and $T_B$, with high probability. For each agent, define its hypothetical length-$L_{\mathrm{LE}}$ bit string using its first $L_{\mathrm{LE}}$ interactions executing the candidate-election procedure after reset, including interactions after it has stopped generating bits. On the reset-completion and interaction-count events, all these strings are determined by time $T_B$.

We represent each ordered interaction by its unordered pair and an independent fair orientation coin. The reset transitions in Section~\ref{sec:resetting}, and hence the times $\tau_a$, depend only on the unordered schedule and the initial reset states. In the auxiliary execution, the first $L_{\mathrm{LE}}$ candidate interactions after reset are therefore also determined by that schedule. Let $E_{\mathrm{pair}}$ be the event that no unordered pair interacts four or more times before $T_B$. A binomial tail bound and a union bound over pairs give $\Prb(E_{\mathrm{pair}}^c) = O(\log^4 n / n^2)$. For a fixed unordered schedule satisfying the completion events and $E_{\mathrm{pair}}$, the hypothetical strings of two distinct agents share at most three orientation coins. After exposing those coins and the remaining coins used by the first agent, at least $L_{\mathrm{LE}} - 3$ bits of the second agent still depend on independent fair coins. Their collision probability is therefore at most $2^{-(L_{\mathrm{LE}}-3)}$. A union bound over pairs gives $O(n^2/2^{L_{\mathrm{LE}}}) + O(\log^4 n/n^2) = O(1/n)$, in addition to the separately bounded completion failures. The same estimate applies from an awakening configuration: at most one initial bit is fixed at each of its one or two awakened agents, which changes the pairwise bound by only a constant factor.

A candidate that stops generating bits before reaching length $L_{\mathrm{LE}}$ has received a strictly larger $\var{randMax}$, so it cannot regain equality of $\var{randNum}$ and $\var{randMax}$. Some candidate always retains the maximum value generated so far, since generated values never decrease. By time $T_B$, every candidate that can still win has generated $L_{\mathrm{LE}}$ bits. The distinct hypothetical strings therefore give a unique maximum, which propagates to all candidates within another $C_P \log n$ parallel time with high probability~\cite{AAE08}. Thus, exactly one candidate satisfies $\var{randNum} = \var{randMax}$ before any waiting timer expires. All waiting timers expire within an additional $O(\log n)$ parallel time with high probability. Consequently, exactly one candidate becomes the initial sheriff, and all other candidates become recipients.

Badge splitting may begin while some candidates are still completing the election. Starting from the interval $[1, \lceil n/2 \rceil]$ held by the unique sheriff, every split preserves a partition of the identifiers into disjoint intervals. Consider an auxiliary execution that suppresses sheriff departures until all intervals are singletons. After every candidate has left, at most $\lceil n/2 \rceil$ agents are sheriffs, so at least $\lfloor n/2 \rfloor$ recipients remain. For any fixed identifier, its current holder meets a recipient with probability at least $1/n$ per interaction while its interval is not a singleton. At most $\lceil \log_2 \lceil n/2 \rceil \rceil$ such meetings reduce that interval to a singleton. The Chernoff and union-bound argument of~\cite[arXiv version, Lemma~D.5]{ABF+25} therefore guarantees singleton intervals for all identifiers within an additional $O(\log n)$ parallel time with high probability. Lemma~\ref{lem:timer-bounds}, applied with $L_{\mathrm{timer}} = \log n$ and sufficiently large $t_d$, ensures that no distribution timer expires before this time, with high probability. The auxiliary and actual executions consequently agree through the completion of splitting. All sheriffs then have positive distribution timers, and the remaining recipients retain the registers assigned at their initialization. Combining these bounds gives a split configuration within $O(\log n)$ parallel time with high probability.
\end{proof}

\begin{definition}\label{def:gathered}
A configuration is \emph{gathered} if and only if the following conditions hold:
\begin{itemize}
  \item Every agent $a$ satisfies $a.\var{role} = \role{Ranking} \land a.\var{rank} = \bot$.
  \item Let $c_i$ denote the number of agents with $\var{identifier} = i$. For each $i \in \{1, 2, \dots, \lceil n/2 \rceil\}$, there exists exactly one agent $a$ satisfying $a.\var{subRole} = \role{Deputy} \land a.\var{gatherTimer} > 0 \land a.\var{identifier} = i \land a.\var{counter} = c_i \in \{1, 2, 3\}$.
  \item Every other agent $b$ satisfies $b.\var{subRole} = \role{Recipient} \land b.\var{gatherTimer} > 0 \land b.\var{identifier} \neq \bot \land b.\var{counter} > 1$. For each identifier $i$, the recipients with $\var{identifier} = i$ have exactly the counter values in $\{2, \dots, c_i\}$, each appearing once (and none if $c_i = 1$).
  \item For every agent $a$ and every $j \in \{1, 2, \dots, 2\nu\}$, $a.\var{channel}[j] = c_i$ if there exists an identifier $i \in \{1, 2, \dots, \lceil n/2 \rceil\}$ satisfying $g(i) = g(a.\var{identifier})$ and $p(i) = j$, and $a.\var{channel}[j] = 0$ otherwise.
\end{itemize}
\end{definition}

\begin{lemma}\label{lem:gathered}
Starting from any split configuration, the execution reaches a gathered configuration within $O(n/\rho \cdot \log n)$ parallel time with high probability.
\end{lemma}

\begin{proof}
All gathering timers are initially inactive. Consider an auxiliary execution that suppresses departures from $\role{Deputy}$ and $\role{Recipient}$ caused by gathering-timer expiration. For sufficiently large $t_g$, the causal-path bound of Lemma~\ref{lem:timer-bounds}, with $L_{\mathrm{timer}} = n/\rho \cdot \log n$, bounds the probability of an expiration during the time required below. Thus, the bounds for the auxiliary execution can be combined with the timer bound by a union bound.

Every sheriff has a singleton interval, and no distribution timer is copied or reinitialized. The potential-decay estimate in the proof of Lemma~\ref{lem:timer-bounds} applies to arbitrary initial timer values in $[1, t_d]$ and ensures that every sheriff becomes a deputy within $O(\log n)$ parallel time with high probability. Once all $\lceil n/2 \rceil$ deputies have been created, at most $\lfloor n/2 \rfloor$ agents are recipients. A deputy that has used both available labels accounts for two labeled recipients. Consequently, at least $n/4$ deputies still have an unused label while any unlabeled recipient remains. Each such recipient is labeled with probability $\Omega(1/n)$ per interaction, so all recipients receive labels within $O(\log n)$ parallel time with high probability, as in~\cite[arXiv version, Lemma~D.8]{ABF+25}. The deputy with identifier $i$ then has $\var{counter} = c_i \in \{1, 2, 3\}$, and its recipients have distinct counter values $2, \dots, c_i$.

Algorithm~\ref{alg:fastrank2} writes the counter of a deputy into the corresponding channel entry after the creation of the deputy and after each label assignment. Once every deputy has been created and every recipient has been labeled, each final count $c_i$ is therefore already stored by the corresponding deputy. All channel entries are at most their corresponding final counts, and unused entries remain $0$. It remains to propagate each final count throughout its group.

Each group contains between $\nu$ and $2\nu - 1$ deputies, each representing between one and three agents, so the number of agents in the group is $m_g = \Theta(\rho)$. For $m_g \ge 2$, an internal interaction has probability $m_g(m_g - 1)/(n(n - 1)) = \Theta(\rho^2/n^2)$, and its ordered pair is uniform within the group. Chernoff bounds give $\Omega(m_g\log n)$ internal interactions within $O(n^2/\rho \cdot \log n)$ global interactions with high probability. Each channel entry spreads by a two-way epidemic in $O(m_g\log n)$ internal interactions. With sufficiently large constants, the failure probability for each group-channel epidemic is $O(n^{-3})$. There are at most $n$ groups and at most $2\nu \le 2n$ entries per group. Hence, by a union bound, all final counts propagate to every agent in the corresponding group within $O(n/\rho \cdot \log n)$ parallel time, with failure probability $O(1/n)$. A singleton group requires no propagation. On the nonexpiration event, all labeled agents retain positive gathering timers throughout this interval. The resulting configuration is therefore gathered.
\end{proof}

\begin{definition}\label{def:ranked}
A configuration is \emph{ranked} if and only if all agents are in role $\role{Ranking}$ and subrole $\role{Accum}$, every agent $a$ satisfies $a.\var{rank} \neq \bot \land a.\var{turn} = \lfloor \lceil n/2 \rceil / \nu \rfloor \land a.\var{accumTimer} > 0$, all agents have pairwise distinct $\var{rank}$ values, and all agents have the same $\var{total}$ value.
\end{definition}

\begin{lemma}\label{lem:ranked}
Starting from any gathered configuration, the execution reaches a ranked configuration within $O(n/\rho \cdot \log n)$ parallel time with high probability.
\end{lemma}

\begin{proof}
No gathering timer is reinitialized after a gathered configuration is reached. The decay bound of Lemma~\ref{lem:timer-bounds}, applied to initial timer values of at most $t_g$, ensures that the first transition to $\role{Accum}$ occurs within $O(n/\rho \cdot \log n)$ parallel time with high probability. This subrole then propagates to all agents within $O(\log n)$ parallel time with high probability by the epidemic bound of~\cite{AAE08}. For sufficiently large $t_a$, Lemma~\ref{lem:timer-bounds} ensures that this propagation finishes before any accumulation timer expires, with high probability. Each agent initializes $\var{base} \gets \var{total} \gets 0$ and $\var{turn} \gets 1$ upon entry; its $\var{base}$ remains $0$ throughout the first turn even if $\var{total}$ has already increased elsewhere.

For each turn $j$, let $C_j = \sum_{i : g(i) = j} c_i$ and $S_j = \sum_{h < j} C_h$. Inductively, all agents in group $j$ receive exactly the ranks $\{S_j + 1, \dots, S_j + C_j\}$, and every agent holds $\var{total} = S_j + C_j$ before the first transition to turn $j + 1$, or to $\role{Verification}$ in the final turn. In turn~$1$, every agent has $\var{base} = S_1 = 0$. For a subsequent turn $j$, suppose that every agent holds $\var{total} = S_j$ before the first transition to that turn. An agent advancing independently from turn $j - 1$ sets $\var{base} \gets S_j$. If the agent interacts with another agent already in turn $j$, it adopts the turn and base of the latter before receiving the corresponding total. An agent adopting turn $j$ therefore copies the same base. Hence, every agent in turn $j$ has $\var{base} = S_j$.

An agent $a$ in group $j$ computes rank $S_j + a.\var{counter} + \sum_{i=1}^{p(a.\var{identifier})-1} a.\var{channel}[i]$. By the gathered property and the reset of the counter of each deputy to $1$ upon entering $\role{Accum}$, the counter values used for rank computation at identifier $i$ are $1, \dots, c_i$. The channel entries count the agents assigned preceding identifiers in the group, so these ranks are exactly $\{S_j + 1, \dots, S_j + C_j\}$. Each such computation also raises $\var{total}$ to $S_j + C_j$, and this value propagates through an epidemic process. Since these computations use the fixed base, no agent creates a larger total during turn $j$.

The turn value propagates, all agents in the group compute their ranks, and the resulting total propagates within $O(\log n)$ parallel time with high probability, by epidemic and Chernoff bounds. Stopping the timer analysis of turn~$j$ at the first transition to turn~$j+1$ (or to $\role{Verification}$ in the final turn), Lemma~\ref{lem:timer-bounds} applied to the timers of turn~$j$ with sufficiently large $t_a$ ensures that these events precede that first transition. After turn~$j$ has reached every agent, no timer for turn~$j$ is newly initialized; the decay bound then gives the first transition out of turn~$j$ within an additional $O(\log n)$ parallel time. This completes the induction and bounds the duration of each turn.

Let $g_{\mathrm{cnt}} = \lfloor \lceil n/2 \rceil / \nu \rfloor$. Since $\nu = \lceil \rho/4 \rceil$, we have $g_{\mathrm{cnt}} = O(n/\rho)$. Choosing the constants so that each required event fails with probability at most $O(n^{-3})$, uniformly over successful preceding turns, and taking a union bound over at most $O(n^2)$ events gives total failure probability $O(1/n)$. Before the first timer expires in the final turn, every agent has a distinct rank in $\{1, \dots, n\}$, $\var{turn} = g_{\mathrm{cnt}}$, and $\var{total} = n$, while all accumulation timers remain positive. Thus, a ranked configuration is reached within $O(n/\rho \cdot \log n)$ parallel time with high probability.
\end{proof}

\begin{lemma}\label{lem:fastrank-complete}
Starting from any dormant configuration, every agent executes \proc{Initialize\-Verification} within $O(n/\rho \cdot \log n)$ parallel time with high probability, and their $\var{rank}$ values are pairwise distinct and different from $\bot$.
\end{lemma}

\begin{proof}
Lemmas~\ref{lem:split}, \ref{lem:gathered}, and~\ref{lem:ranked} imply that a ranked configuration is reached within $O(n/\rho \cdot \log n)$ parallel time with high probability. No further accumulation timer is initialized, so the decay bound of Lemma~\ref{lem:timer-bounds} makes all remaining timers inactive within an additional $O(\log n)$ parallel time with high probability. Every agent leaving the final turn executes \proc{Initialize\-Verification}, which preserves its rank. Since $n/\rho \ge 1$, the additional time is absorbed by the claimed bound.
\end{proof}

\subsection{Ranking-Phase Control}\label{app:ranking-control}

The procedure $\proc{Ranking}$ executes \proc{Sublinear\-Ranking} when $\rho^2 \le n$ and \proc{Fast\-Ranking} otherwise. Both subprotocols enter verification through \proc{InitializeVerification}, defined in Section~\ref{sec:verification}, which preserves the rank of the agent and initializes the corresponding verification variables.

For $\rho^2 \le n$, \proc{Sublinear\-Ranking} initializes the candidate-election registers of an entering agent as in Section~\ref{sec:fast-ranking}, initializes the phase clock and leader indicator to $a.\var{clock} \leftarrow 0$ and $a.\var{leader} \leftarrow 0$, sets $a.\var{mode} \leftarrow \bot$ (outside ranking mode), and sets $a.\var{cand} \leftarrow 1$ (as in Algorithm~\ref{alg:resetfunc}). During phase~$0$ only, agents execute the candidate-election part of Algorithm~\ref{alg:fastrank1}, replacing the candidate-subrole guard with $\var{cand} = 1$. When the waiting timers expire, the agents set $\var{cand} \gets 0$ and record the election result in the leader indicator instead of becoming sheriffs or recipients. The winner reloads its existing $\var{waitTimer}$ to $t_w$ and uses it as the responder-decremented startup delay of~\cite[Algorithm~2, Lines~14--15]{Sud26}, allowing no clock increment until it expires. By Lemma~\ref{lem:split} and Chernoff bounds, the election and this delay are completed within $O(\log n)$ parallel time with high probability, and all agents finish the election before the first clock increment. The clock therefore starts with a unique leader and all clocks equal to $0$.

We shift the ranking interval to $T_{\mathrm{start}} = 2$ while preserving the phase-interval lengths of~\cite[Section~7]{Sud26}. In phase~$1$, agents enter the ranking mode, perform the initialization of~\cite[Table~3]{Sud26}, and additionally set $\var{cand} \gets 0$. Lemma~6 of~\cite{Sud26} ensures that all agents are initialized before phase~$2$ starts. The cited clock and ranking updates are performed only between two ranking agents. Upon reaching phase $T_{\mathrm{end}}$, an endpoint executes \proc{Initialize\-Verification} and the procedure returns. For a mixed ranking/verification pair, the ranking endpoint executes the same initialization, preserving its rank, and the procedure returns before ordinary verification is executed. By Lemma~\ref{lem:sublinear-handoff}, all ranks are distinct before the first handoff, which then propagates through an epidemic process within $O(\log n)$ parallel time with high probability.

A fallback timer ensures that agents leave the ranking phase even if rank assignment fails. Each agent $a$ maintains an additional variable $a.\var{fallbackTimer} \in \{0, 1, \dots, t_f\}$. We set $t_f \in \Theta(\sqrt{n}\log n)$ if $\rho^2 \le n$, and $t_f \in \Theta(n/\rho \cdot \log n)$ otherwise, with sufficiently large constant factors. Algorithm~\ref{alg:ranking} initializes this timer when an agent enters role $\role{Ranking}$, executes the selected ranking subprotocol, and then decrements the timer of each endpoint remaining in role $\role{Ranking}$, with saturation at $0$. This decrement includes the interaction in which the timer is initialized. When the timer reaches $0$, the agent executes \proc{Initialize\-Verification}, regardless of whether its rank has been assigned.

\begin{algorithm}[!htbp]
\caption{$\proc{Ranking}(a_0, a_1)$}
\label{alg:ranking}
\ForEach{$i \in \{0, 1\}$ with $a_i.\var{role}$ becoming $\role{Ranking}$ in this interaction}{
  $a_i.\var{fallbackTimer} \leftarrow t_f$\;
}
\eIf{$\rho^2 \le n$}{
  Execute $\proc{SublinearRanking}(a_0, a_1)$\;
}{
  Execute $\proc{FastRanking}(a_0, a_1)$\;
}
\ForEach{$i \in \{0, 1\}$ with $a_i.\var{role} = \role{Ranking}$}{
  $a_i.\var{fallbackTimer} \leftarrow \max(0, a_i.\var{fallbackTimer} - 1)$\;
  \If{$a_i.\var{fallbackTimer} = 0$}{
    Execute $\proc{InitializeVerification}(a_i)$\;
  }
}
\end{algorithm}

\begin{proof}[Proof of Lemma~\ref{lem:ranking-fallback}]
Let $T = \sqrt{n}\log n$ if $\rho^2 \le n$, and $T = n/\rho \cdot \log n$ otherwise. Consider an auxiliary execution that suppresses fallback transitions and additional reset triggers. By the initialization and handoff above and Lemmas~\ref{lem:sublinear-time} and~\ref{lem:fastrank-complete}, the ranking subprotocol completes within $AT$ parallel time with high probability for some constant $A > 0$. For each agent, the number of interactions during this interval follows a binomial distribution with mean at most $2AT + O(1)$. Since $T = \Omega(\log n)$, Chernoff bounds and a union bound yield a constant $C > 0$ such that every agent participates in fewer than $CT$ interactions during the interval with high probability. Choose $t_f = \lceil CT \rceil$. Each timer is decremented at most once per interaction involving the corresponding agent, including the interaction in which it is initialized. Thus, no fallback timer expires during this interval, regardless of the different initialization times. On the successful ranking trajectory, Lemma~\ref{lem:async-init} also excludes verification triggers. The actual execution therefore coincides with the auxiliary execution until all agents have entered verification, proving both claims.

If no additional reset occurs, the fallback timer also forces agents to leave the ranking phase after an unsuccessful ranking execution. By the reset guarantee, all agents enter role $\role{Ranking}$ within $O(\log n)$ parallel time with high probability. After these initializations, Chernoff bounds ensure that every agent participates in at least $t_f$ further interactions within $O(T)$ parallel time with high probability. Any agent remaining in role $\role{Ranking}$ decrements its timer at every such interaction and therefore executes \proc{Initialize\-Verification} within this time, even if the ranking subprotocol has not completed.
\end{proof}

\section{Proofs for the Resetting Phase}\label{app:resetting}

\paragraph{Implementation clarifications for \proc{Propagate\-Reset}.}
We implement \proc{Propagate\-Reset}~\cite[Protocol~2]{BCC+21} with four concrete rules: (i)~``just became $0$'' refers to a positive $\var{resetcount}$ becoming $0$ upon update (with $\var{delaytimer}$ decrementing saturately at $0$); (ii)~role checks inspect the other agent's role; (iii)~each exit test uses the updated timers and the roles recorded at the start of the loop; and (iv)~both exit tests are evaluated simultaneously before executing the selected $\proc{ResetFunction}$.

\begin{lemma}[Reset propagation under repeated triggers]\label{lem:reset-prop}
From any partially triggered configuration, the execution reaches an awakening configuration within $O(\log n)$ parallel time w.h.p., even if $\proc{Verification}$ invokes $\proc{TriggerReset}$ again during reset propagation.
\end{lemma}

\begin{proof}
We extend $\var{resetcount}$ to agents outside role $\role{Resetting}$ by assigning them the value $0$. The update $(x, y) \leftarrow (\max\{x - 1, y - 1, 0\}, \max\{x - 1, y - 1, 0\})$ is monotone in both arguments~\cite[Observation~3.1]{BCC+21}, while each additional trigger sets both counters to $R_{\max}$. Therefore, under the same interaction schedule, the counter values in the actual execution dominate those in an auxiliary execution in which all additional triggers are suppressed. By~\cite[Lemma~3.2]{BCC+21}, all counters in the auxiliary execution, and hence those in the actual execution, become positive within $O(\log n)$ parallel time with high probability.

At this point, all agents are in role $\role{Resetting}$, so no further verification triggers can occur until the first agent leaves this role. By~\cite[Lemma~3.3]{BCC+21} and the choice of $D_{\max}$, all agents become dormant before the first exit, within an additional $O(\log n)$ parallel time with high probability. The bounded delay timers then ensure that an awakening configuration is reached within another $O(\log n)$ parallel time~\cite[Theorem~3.4]{BCC+21}.
\end{proof}

\begin{lemma}[Triggered reset]\label{lem:triggered-reset}
If $\proc{ResetFunction}$ changes an agent's role out of $\role{Resetting}$, then from any partially triggered configuration the execution reaches an awakening configuration within $O(\log n)$ parallel time w.h.p., and absent further triggers every agent executes $\proc{ResetFunction}$ once within an additional $O(\log n)$ parallel time w.h.p.
\end{lemma}

\begin{proof}
The first claim follows from Lemma~\ref{lem:reset-prop}. After awakening, in the absence of further triggers, each awakened agent causes any dormant agent encountered in an interaction to execute $\proc{ResetFunction}$. By~\cite[Corollary~2.8]{BCC+21}, this epidemic reaches every agent within $O(\log n)$ parallel time with high probability. All extended reset counters remain $0$, so agents that leave $\role{Resetting}$ cannot re-enter this role. Consequently, every agent executes $\proc{ResetFunction}$ exactly once, including the agent or agents whose executions produced the awakening configuration.
\end{proof}

\begin{lemma}[Recovery from an arbitrary configuration]\label{lem:reset-recovery}
From any configuration of $\Prk$, the execution reaches either an awakening configuration or a configuration with no $\role{Resetting}$ agents within $O(\log n)$ parallel time both w.h.p.\ and in expectation.
\end{lemma}

\begin{proof}
The recovery argument of~\cite[Corollary~3.5]{BCC+21}, together with $D_{\max} = \Theta(\log n)$ and Lemma~\ref{lem:reset-prop} applied at the first additional trigger, yields the high-probability bound uniformly over all initial configurations. Saturation at $0$ can only cause timer expiration to occur earlier in the timer-decrement branch, while the simultaneous evaluation of the exit tests preserves the awakening epidemic. Thus, there exists a constant $K > 0$ such that the conditional probability of reaching either target set within the next $K \log n$ parallel time is at least $1/2$. Applying this bound over successive intervals yields a geometric tail and an expected recovery time of $O(\log n)$.
\end{proof}

\section{Full Proof of Theorem~\ref{thm:main}}\label{app:mainproof}

\begin{proof}[Proof of Theorem~\ref{thm:main}]
Let $T = n/\rho \cdot \log \rho$ and $T_{\mathrm{hp}} = n/\rho \cdot \log n$. For $\rho^2 \le n$, we have $\sqrt{n}\log n = O(T)$ by monotonicity of $x / \log x$ for $x \ge 3$ (with $\rho = 2$ checked directly); for $\rho^2 > n$, $\log n < 2\log \rho$ gives $n/\rho \cdot \log n = O(T)$. Hence both ranking subprotocols complete within $O(T)$ time w.h.p., $t_f = O(T)$, and $\log n = O(T)$ for all $2 \le \rho \le n$.

\emph{Awakening to $\Ssafe$.} Starting from an awakening configuration (in which one or two agents have already executed $\proc{ResetFunction}$ while all others are dormant), consider an auxiliary execution with additional $\proc{TriggerReset}$ calls suppressed. By Lemma~\ref{lem:triggered-reset}, every remaining agent executes $\proc{ResetFunction}$ exactly once (initializing its fallback timer in the same interaction) within $O(\log n)$ time w.h.p. Because the proofs in Appendix~\ref{app:ranking} allow agents to initialize asynchronously within $O(\log n)$ time (including one or two agents awakened at the start), the guarantees of Lemmas~\ref{lem:sublinear-summary}--\ref{lem:ranking-fallback} apply verbatim from any awakening configuration: all agents obtain pairwise distinct valid ranks and invoke \proc{Initialize\-Verification} within $O(T)$ time w.h.p. Initially no agent is in $\role{Verification}$, all reset counters stay $0$, and upon entering $\role{Verification}$ each agent's role, rank, and verification vectors are untouched by ranking and resetting. By Lemma~\ref{lem:async-init}, no verification trigger occurs and the population reaches $\Ssafe$, on which event the auxiliary and actual executions coincide. Thus from any awakening configuration, $\Ssafe$ is reached within $O(T)$ time w.h.p.

\emph{Non-resetting to $\Ssafe$ or partially triggered.} From a configuration with no $\role{Resetting}$ agents, until a reset occurs every agent remaining in $\role{Ranking}$ decrements its fallback timer on each interaction and invokes \proc{Initialize\-Verification} after at most $t_f + 1$ interactions. Hence all agents enter $\role{Verification}$ (or trigger a reset) within $O(t_f + \log n) = O(T)$ expected time and (by Chernoff and union bounds) $O(T_{\mathrm{hp}})$ time w.h.p. Once all agents are in $\role{Verification}$, any invalid rank resets within $O(1)$ expected ($O(\log n)$ w.h.p.) time, and any valid-rank configuration outside $\Ssafe$ triggers a reset within $O(T)$ expected and $O(T_{\mathrm{hp}})$ w.h.p.\ time by Lemma~\ref{lem:global-detection}.

\emph{Global w.h.p.\ and expected stabilization.} From any initial configuration, Lemma~\ref{lem:reset-recovery} reaches an awakening or non-resetting configuration within $O(\log n)$ time w.h.p. In the latter case, the preceding bound reaches $\Ssafe$ or a partially triggered configuration within $O(T_{\mathrm{hp}})$ time w.h.p.; from a partially triggered configuration, Lemma~\ref{lem:reset-prop} reaches an awakening configuration within $O(\log n)$ time w.h.p.\ (even under repeated triggers), which then reaches $\Ssafe$ within $O(T)$ time w.h.p. Since $\log n = O(T)$ and $T = O(T_{\mathrm{hp}})$, a union bound gives $O(T_{\mathrm{hp}})$ w.h.p.\ time from any configuration. Because these bounds hold uniformly over initial configurations and conditionally at stopping times, applying Markov's inequality to the $O(T)$ expected bound from non-resetting configurations together with the reset and awakening bounds yields constants $K, p > 0$ (independent of $n, \rho$) such that $\Ssafe$ is reached within $KT$ parallel time with probability at least $p$ from any configuration. Repeating $KT$-length epochs dominates the number of epochs by a geometric($p$) random variable, giving $O(T)$ expected time and probability-$1$ convergence. By Lemma~\ref{lem:closure}, $\Ssafe$ is closed and safe. Finally, fix a constant $n_0$ large enough for the uniform success bound above. For $2 \le n < n_0$, agents use ranks $\{1, \dots, n\}$ directly as states: whenever two agents with equal ranks meet, the responder advances its rank by one cyclically (modulo~$n$, shifted to $\{1, \dots, n\}$), while all other interactions leave ranks unchanged. Under this rule, the number of distinct occupied ranks never decreases, and whenever any rank is duplicated, a sequence of at most $n$ interactions can move one extra copy forward to the first empty rank; since each such sequence has positive probability, every fixed $n < n_0$ reaches distinct ranks in finite expected time and with probability~$1$, while keeping the asymptotic space and time bounds unaffected.

\emph{Space complexity.} Resetting, \proc{Sublinear\-Ranking}, \proc{Fast\-Ranking}, and verification use $O(\log^2 n)$, $n^{O(1)}$, $2^{\rho+O(\log n)}$, and $2^{\rho+O(1)}$ auxiliary states (Lemmas~\ref{lem:verif-states}, \ref{lem:sublinear-summary}, \ref{lem:fastrank-summary}); with polynomial overhead for role, rank, and fallback timer over disjoint phase state spaces, total space is $2^{\rho+O(\log n)}$.
\end{proof}

\section{Explicit Parameter Choices}\label{app:params}

\begin{proof}[Proof of Lemma~\ref{lem:explicit-params}]
Put $T_{\mathrm{fast}} = (n/\rho)\ln n$. All times below are measured in parallel time, and integer rounding is absorbed by the strict margins for sufficiently large $n$. We verify the parameter choices stated in Lemma~\ref{lem:explicit-params}.

We first consider the reset bounds in Lemmas~\ref{lem:reset-prop}, \ref{lem:triggered-reset}, and~\ref{lem:reset-recovery}. For $R_{\max} = \lceil 60\ln n \rceil$, reset propagation completes within $4\ln n$ with high probability~\cite[Lemma~3.2]{BCC+21}. In the counter-decay analysis, the potential $\Psi = \sum_a (5^{a.\var{resetcount}} - 1)$ satisfies $\E[\Psi_{t+1} \mid \Psi_t] \le (1 - 6/(5n))\Psi_t$. Consequently, the probability that any positive counter remains after $85\ln n$ is at most $(5/4)n^{1 + 60\ln 5 - 102} = O(n^{-4.43})$. During this interval, a delay timer with $D_{\max} = \lceil 200\ln n \rceil$ expires with probability at most $O(n^{1 - [200\ln(20/17) - 30]}) = O(n^{-1.50})$, since the mean number of participating interactions is $170\ln n + O(1)$. Thus, with high probability, all agents become dormant before any agent leaves role $\role{Resetting}$.

We next verify the bounds used in Lemmas~\ref{lem:split}, \ref{lem:gathered}, and~\ref{lem:ranked}. The concentration bounds in the proof of Lemma~\ref{lem:split} guarantee initialization by $8\ln n$, completion of bit generation by $18\ln n$, propagation of the maximum value by $26\ln n$, waiting-timer expiration between $30\ln n$ and $75\ln n$, and completion of splitting by $95\ln n$, measured from awakening. Hence, distribution timers must remain positive for $65\ln n$. In Lemma~\ref{lem:gathered}, once a split configuration is reached, all badge intervals are singletons and $\var{distTimer}$ is never copied or reinitialized; hence each sheriff's number of participating interactions over $560\ln n$ parallel time stochastically dominates $X \sim \mathrm{Bin}(\lceil 560n\ln n \rceil, 2/n)$ with $\E[X] = 1120\ln n + O(1)$. By a multiplicative Chernoff bound, $\Prb[X < \lceil 1000\ln n \rceil] \le O(n^{-120^2/(2\cdot 1120)}) = O(n^{-45/7})$, and a union bound over all sheriffs gives failure probability $O(n^{-38/7})$, avoiding the looser general decay bound of Lemma~\ref{lem:timer-bounds}. Including labeling and group-channel epidemics, Lemma~\ref{lem:gathered} requires $560\ln n + 16\ln n + 48T_{\mathrm{fast}} \le 624T_{\mathrm{fast}}$, while each accumulation turn requires $19\ln n$ for computation and propagation: setting time $0$ at the first agent's entry into a turn, two-way epidemic propagation moves all agents to the same turn within $8\ln n$ (after which no timer for that turn is newly initialized), every agent participates at least once by $11\ln n$ (failure probability at most $n e^{-6\ln n} = n^{-5}$), and the same two-way epidemic propagates the final $\var{total}$ by $19\ln n$. (For any group of $s$ agents with $i$ informed, an interaction informs a new agent with probability $\frac{2i(s-i)}{n(n-1)} \ge \frac{s\min\{i,s-i\}}{n(n-1)}$; splitting at $\lceil s/2 \rceil$ and coupling each half with coupon collection over $4n(n-1)\ln n / s$ interactions yields failure probability at most $s n^{-4}$ per half, hence $8\ln n$ globally and $32T_{\mathrm{fast}}$ within a group of size $s \ge \rho/4$.) Substituting these durations into the causal-path bound of Lemma~\ref{lem:timer-bounds} yields an early-expiration probability of $O(n^{-6})$ in each case, using $4e \cdot 65/1000 < 0.707$, $4e \cdot 624/7000 < 0.970$, and $4e \cdot 19/260 < 0.795$. For decay, Lemma~\ref{lem:timer-bounds} gives $9720T_{\mathrm{fast}}$ until the first accumulation turn; within each accumulation turn, measuring $370\ln n$ of decay from time $8\ln n$ (in parallel with computation and propagation, total $378\ln n$ per turn including the final handoff) gives decay failure probability at most $n 4^{\lceil 260\ln n \rceil} e^{-370\ln n} = O(n^{-8.56})$, so every turn succeeds with failure probability $O(n^{-3})$. These bounds also establish Lemma~\ref{lem:fastrank-complete}.

We now consider Lemma~\ref{lem:sublinear-handoff}. The startup delay prevents clock advancement before $80\ln n$, after the election completes by $75\ln n$, and the startup procedure finishes by $300\ln n$ after awakening. For $c_M = 1500$, the clock potential $\Phi_{\mathrm{clk}} = \sum_a n^{a.\var{clock}}$ satisfies $\E[\Phi'_{\mathrm{clk}} \mid \mathcal{F}] \le (1 + 2/n)\Phi_{\mathrm{clk}}$. Markov's inequality guarantees a phase duration of at least $700\ln n$, with failure probability at most $2n^{-99}$; propagation leaves a common interval of $680\ln n$, with failure probability $O(n^{-3})$ per phase. The binary-path bound gives completion of the first stage within $20\sqrt{n}\,\ln n$, with failure probability $O(n^{-7})$, which fits within the available $680(3m - 1)\ln n$ (where $m = \lceil \sqrt{n} \rceil$ as in Appendix~\ref{app:sublinear-ranking}).

After the successful completion of the first stage, there are exactly $n-m$ donors, whose ranks belong to $[1, n-m]$ and remain unchanged throughout the second stage. By the nonce-generation rule described in Appendix~\ref{app:sublinear-ranking}, during the common interval of each nonce-generation phase, a candidate that has not yet completed its nonce obtains a new bit whenever it interacts with a donor, regardless of the orientation of the interaction. Hence, its conditional sampling probability per interaction is
$2(n-m)/(n(n-1)) \geq 1/(2n)$
for sufficiently large $n$.

Let $\sigma$ be the beginning of the common interval of the nonce-generation phase, and consider the next $N = \lceil 32n\ln n \rceil$ interactions without conditioning on the future duration of that interval. Conditional on the execution history at $\sigma$, for any fixed candidate, the number of interactions involving that candidate and a donor stochastically dominates a binomial random variable $X$ with parameters $N$ and $1/(2n)$. Thus, $\mu = \E[X] \geq 16\ln n$. Since $L_{\mathrm{nonce}} = \lceil 2\log_2 n \rceil \le 4\ln n \le \mu/4$, a Chernoff bound gives
$\Prb[X < L_{\mathrm{nonce}}] \leq \exp(-9\mu/32) \leq n^{-9/2}$.
Taking a union bound over at most $n$ candidates, the probability that any candidate fails to generate $L_{\mathrm{nonce}}$ bits within these interactions is at most $n^{-7/2}$.

On the event that the common interval lasts for at least $N$ interactions, every candidate that participates in at least $L_{\mathrm{nonce}}$ such interactions completes its nonce. Consequently, nonce generation completes within $32\ln n + 1/n$ parallel time, with failure probability at most $n^{-7/2}$ in addition to the phase-clock failure probability. By the independence argument in the proof of Lemma~\ref{lem:sublinear-handoff}, the probability of a nonunique maximum is bounded separately without conditioning on the completion of nonce generation.

During the subsequent comparison phase, the maximum nonce propagates to all agents within $16\ln n + 1/n$ parallel time, with failure probability at most $2n^{-3}$. Since both $32\ln n + 1/n$ and $16\ln n + 1/n$ are smaller than the common-interval length of $680\ln n$, nonce generation and comparison fit within their respective phases, yielding a deadline failure probability of $O(n^{-3})$ per round. Each clock increment requires at most $20\ln n + 2/n$; since $c_M T_{\mathrm{end}} \le 15000\sqrt{n}$, the total clock time is at most $310000\sqrt{n}\,\ln n$ with high probability.

Finally, we verify the fallback bounds in Lemma~\ref{lem:ranking-fallback}. For \proc{Fast\-Ranking}, the bound $g_{\mathrm{cnt}} = \lfloor \lceil n/2 \rceil / \nu \rfloor \le 3n/\rho$ gives a total time of $100\ln n + 95\ln n + 624T_{\mathrm{fast}} + 9720T_{\mathrm{fast}} + 378g_{\mathrm{cnt}}\ln n + O(1) \le 11673T_{\mathrm{fast}} + O(1)$ from dormancy, and hence at most $11700T_{\mathrm{fast}}$. The mean number of participating interactions is at most $23400T_{\mathrm{fast}} + O(1)$, and $24000\ln(40/39) - 600 > 7.62$ yields a fallback-expiration probability of $O(n^{-6})$. For \proc{Sublinear\-Ranking}, initialization and handoff give a total time of at most $400000\sqrt{n}\,\ln n$, with a mean number of participating interactions of at most $800001\sqrt{n}\,\ln n$, less than half of $t_f = \lceil 2000000\sqrt{n}\,\ln n \rceil$. Chernoff bounds therefore exclude fallback expiration with high probability.

These estimates establish the parameter bounds required by Lemma~\ref{lem:explicit-params}.
\end{proof}

\end{document}